\pdfoutput=1
\documentclass{iopconfser}
\usepackage[numbers,sort&compress]{natbib}
\usepackage[colorlinks, linkcolor=blue, citecolor = blue, urlcolor = blue]{hyperref} 

\usepackage{amsmath}
\usepackage{amssymb}
\usepackage[title, toc]{appendix}
\usepackage{booktabs} 
\usepackage{braket}
\usepackage{graphicx}
\usepackage{dcolumn}
\usepackage{bm}
\usepackage{xcolor}

\usepackage{caption}
\usepackage{subcaption}
\usepackage{amsthm}

\newcommand{\kij}{k_{ij}}
\newcommand{\kji}{k_{ji}}

\newcommand{\sigmabl}{\hat{\sigma}_{\textrm{OT}}}
\newcommand{\sigmatur}{\hat{\sigma}_{\textrm{TUR}}}
\newcommand{\sigmaps}{\sigma^{\mathrm{ps}}}
\newcommand{\sigmacgps}{\sigma^{\mathrm{ps}}_{\mathrm{CG}}}

\newcommand{\eps}{\varepsilon}
\DeclareMathOperator{\Var}{Var}

\begin{document}

\title{Estimating entropy production in Markov networks: Thermodynamic uncertainty relation versus observed transitions}

\author{Jann van der Meer}

\affil{Department of Physics No. 1, Graduate School of Science, Kyoto University, Kyoto 606-8502, Japan}

\email{vandermeer.jann.57d@st.kyoto-u.ac.jp}

\begin{abstract}
Quantifying dissipation from partially observed trajectories via lower bounds on total entropy production is a central problem in stochastic thermodynamics and thermodynamic inference. 
For partially observed Markov networks, two distinct estimates arise from the thermodynamic uncertainty relation (TUR) and the observed time asymmetry in the sequence of transitions and waiting times.
To determine which estimator performs better, we first formulate a tightened TUR for partially observed networks by optimizing over hidden currents.
The resulting coarse-grained (or contracted) pseudo-entropy-production bound admits an electrical-network interpretation, quantifies the limits of inferring entropy production from visible currents, and vanishes when the observed currents stall.
Second, we show that the observed-transition estimator is at least as strong as the TUR to leading order near equilibrium, corroborating why counterexamples lie far from equilibrium. Conversely, we construct an analytical example showing that far from equilibrium this ordering can be reversed by an arbitrarily large factor. In this example, the TUR outperforms the observed-transition estimator substantially, but recovers only a small fraction of the total dissipation. This finding also demonstrates that relative comparisons between estimators need not reflect their absolute performance. 
\end{abstract} 

\section{Introduction}

The thermodynamic uncertainty relation (TUR) \cite{bara15, ging16} -- one of the most influential results in stochastic thermodynamics \cite{peli21, shir23, seif25} of the past decade -- connects the statistics of a fluctuating current to the dissipation required to sustain it at a given precision. As a model-free, universal, and operationally accessible lower bound on entropy production from the fluctuations of a single observed current, this result has significantly shaped the emerging subfield of thermodynamic inference \cite{seif19, seif26}, which aims at reconstructing kinetic and thermodynamic properties of partially hidden systems from partial trajectory data. In its finite-time formulation for a continuous-time Markov jump process in a nonequilibrium steady state \cite{piet17, horo17}, the bound reads
\begin{equation}
 \widehat{\sigma}_{\mathrm{TUR}} \equiv \frac{2\langle Q\rangle^2}{T\,\operatorname{Var}(Q)} \leq \sigma
 \label{eq:intro-tur}
\end{equation}
for a time-integrated current $Q$ measured over a duration $T$, with $\sigma$ denoting the total steady-state entropy-production rate and with Boltzmann's constant set to unity. The relation~\eqref{eq:intro-tur} can be read both as a fundamental upper bound on current precision at fixed dissipation and as an operational lower bound on dissipation $\widehat{\sigma}_{\mathrm{TUR}}$ inferred from the observed current $Q$. These complementary perspectives motivate distinct, although not mutually exclusive, directions in which the TUR can be refined. 

In the context of thermodynamic inference, particularly in partially hidden systems where the total entropy production is not directly accessible and therefore estimated, several questions arise: How much of the total entropy production can the TUR recover? How does its estimate compare with other bounds constructed from the same observations? Viewed as a bound on precision, on the other hand, one may ask whether tighter constraints on current fluctuations can be obtained by incorporating dynamical information beyond entropy production alone. Such refinements also have implications for thermodynamic inference: If a sharper precision bound $B$ satisfies
\begin{equation}
    \widehat{\sigma}_{\mathrm{TUR}} \leq B \leq \sigma
 \label{eq:intro-bound}
,\end{equation}
it implies an upper bound $B/\sigma \geq \widehat{\sigma}_{\mathrm{TUR}}/\sigma$ on the fraction of entropy production recovered by the TUR and therefore addresses the first of the questions above. Limitations of TUR-based entropy production inference can therefore be revealed by refined bounds on precision incorporating additional dynamical information that can tighten the TUR, for example refinements of the TUR that resolve individual cycles \cite{piet16, pole16}, kinetic uncertainty relations (KURs) that involve dynamical activity \cite{garr17, terl18} and their combination with the TUR \cite{vo22} as well as the more recent clock uncertainty relations involving the mean residual time \cite{maci24, prec25}. For the present work, the pseudo-entropy production bound \cite{shir21} is of particular relevance, as it employs and explicitly optimizes the Fisher-information framework for TURs developed in preceding works \cite{dech18b, hase19a, dech18a} and is therefore tighter than both the KUR and the TUR.

This work focuses on the inference perspective on Eq. \eqref{eq:intro-tur} in discrete Markovian systems. Techniques to infer dissipation from the TUR typically focus on the short-time limit, in which suitably chosen currents can saturate the TUR \cite{busi19, mani20, otsu20, vanv20a}. Other refinements incorporate multiple currents \cite{dech18b} or correlations with state observables \cite{dech21}. Besides TUR-based methods, a second large group of estimators for entropy production builds on the relation between dissipation and time-reversal asymmetry \cite{kawa07, gome08a, gome08b, rold10}, which can be adapted to a variety of situations including, for instance, Markovian events \cite{vdm23, degu24}, milestoned observations \cite{blom24}, excursions \cite{fius25, fius25a}, non-Markovian trajectories \cite{schw26} and faulty observations of states and transitions \cite{song24a, vdm25, bao26}. This group also includes the framework developed in Refs. \cite{vdm22, haru22} for individually resolved transitions in an otherwise hidden Markov network, which will be discussed in more detail below and has been generalized and extended to various situations including periodic driving \cite{maie24, haru24}, finite statistics \cite{frit25} and indistinguishable, misattributed or missed transitions \cite{erte24, vdm25, maie26, maie26a}. There are also estimation techniques for dissipation in discrete systems which fall into neither of the two categories directly and utilize, for example, waiting times between transitions in lumped states \cite{skin21a}, time-symmetric counting events \cite{piet24}, antisymmetric signatures in correlations \cite{ohga23, shir23a, raux26} and variational characterizations of entropy production \cite{agui26}.

The present work assumes that individual transitions along selected edges in an otherwise hidden Markov network can be detected and compares two particular estimators for entropy production that apply to this setting. The first estimator is $\widehat{\sigma}_{\mathrm{TUR}}$, which can be determined from the statistics of fluctuating currents $J = Q/T$ through any of the observed edges or a linear combination of these currents. The second estimator is the observed-transition estimator from Refs. \cite{vdm22, haru22}, here denoted as $\sigmabl$, which is simultaneously the time-asymmetry between the forward and time-reversed process and the thermodynamically consistent entropy production rate of the semi-Markov process that describes the observed trajectory. It is already known that there can be no simple ordering between $\sigmabl$ and $\sigmatur(J)$: The former satisfies $\sigmabl = \sigma$ whenever any driven cycle contains at least one observed transition, which includes a single observed edge in a driven unicycle as a special case \cite{vdm22}. The remaining conceivable ordering, $\sigmatur(J) \leq \sigmabl$, has been ruled out by a numerical counterexample \cite{gu26}. However, to produce this violation $\sigmatur(J) > \sigmabl$, rather extreme conditions are needed: In the reported counterexample, the largest reported relative violation of $\sigmatur(J)/\sigmabl - 1 \simeq 10^{-2}$ already requires a strongly driven system in which both estimators capture only about $30\%$ of the underlying dissipation so that neither is a good estimate of the mean entropy production rate.

In this context, the previously raised general questions can be given a more specific form: First, can the relative violation $\sigmatur(J)/\sigmabl$ be made arbitrarily high and, if so, can we intuitively understand or analyze such an example analytically? Second, can the techniques known from the derivation of generalized TURs aid us in assessing the limitations of $\sigmatur$ as an estimator of entropy production, for example by identifying certain regimes in which it is outperformed by $\sigmabl$? This work provides the following answers to these questions: First, we explicitly construct and solve a network in which $\sigmatur(J)/\sigmabl$ can become arbitrarily high. Second, we show that in a perturbation around equilibrium $\sigmatur(J) \leq \sigmabl$ holds to lowest order for all currents $J$, which explains why counterexamples are necessarily far from equilibrium. These results are presented in Section \ref{sec:tur-vs-bl}. Third, we present a refinement of the TUR that adapts the pseudo-entropy production bound of Ref. \cite{shir21} to the setting of a few visible transitions in an otherwise hidden network. The result derived in this work, introduced in Sec. \ref{sec:cgtur} as the coarse-grained TUR (CGTUR), reduces to the pseudo-entropy production bound if the entire network is visible and is genuinely tighter if not all driven cycles are visible. The CGTUR remains conclusive at stalling conditions and, as investigated in Section \ref{sec:tur-vs-bl}, can reveal limitations of TUR-based inference of entropy production by identifying conditions under which $\sigmatur(J) \leq \sigmabl$ holds true. The results are discussed in a concluding perspective in Section \ref{sec:discussion}.

\section{Set-up and notation} 
\label{sec:setup}

\subsection{Discrete dynamics on a Markov network}
We consider a Markov jump process on a discrete configuration space of $N$ states. We assume continuous-time dynamics, which is characterized by the transition rates $\kij$ to jump to state $j$ given the system is currently in state $i$. The Markov property ensures that the transition rates $\kij$ can only depend on the states $i,j$ and the time parameter $t$, but not the past dynamics prior to time $t$. Here we assume time-independent rates $\kij$.

In this case, the probability $p_i(t)$ to be in state $i$ at time $t$ evolves according to the master equation
\begin{align}
    - \dot{p}_i(t) = \sum_{j \neq i} [ p_i(t) \kij - p_j(t) \kji]
    \label{eq:intro:master}
.\end{align}
Assuming that all states in the network are connected, the dynamics according to Eq. \eqref{eq:intro:master} relaxes to the unique stationary or steady state $p^s_i$ satisfying $\partial_t p^s_i = 0$. Defining the steady-state probability currents and the traffic at edge $(ij)$ as
\begin{align}
    j_{ij} & = p^s_i \kij - p^s_j \kji \label{eq:intro:current} \\
   \mathrm{and} \quad t_{ij} & = p^s_i \kij + p^s_j \kji =: 1/R_{ij} \label{eq:intro:traffic}
,\end{align}
respectively, the steady state is characterized by $\sum_j j_{ij} = 0$. For later convenience, we also introduce $R_{ij}$ as the inverse traffic of an edge with $t_{ij} > 0$. Assuming that $\kij > 0$ implies $\kji > 0$, the mean entropy-production rate in the steady state is finite and given by \cite{schn76, seif25}
\begin{equation}
    \sigma = \sum_{i < j} j_{ij} \ln \left(\frac{p^s_i \kij}{p^s_j \kji}\right).
    \label{eq:intro:sigma}
\end{equation}
A description of the stochastic dynamics that is equivalent to Eq. \eqref{eq:intro:master} can be given in terms of path weights. Let $\gamma$ denote a path from initial time $0$ to final time $T$, which visits the states $\gamma_0 = \gamma(0), \gamma_1, \dots, \gamma_n = \gamma(T)$. The trajectory has $n$ jumps in total, with the $j$-th jump occurring at time $t_j$ and $t_0 = 0$ for convenience. Defining $\sum_{j \neq i} k_{ij} = r_i$ as the escape rate of state $i$, the path weight of $\gamma$ is given by
\begin{align}
    P[\gamma] & = p_{\gamma(0)}  P[\gamma|\gamma(0)] \\
    & = p_{\gamma(0)}^s \prod_{j = 1}^n \left( e^{- (t_j - t_{j-1}) r_{\gamma_{j-1}}} k_{\gamma_{j-1} \gamma_{j}} \right) e^{- (T - t_{n}) r_{\gamma_n}}
    \label{eq:intro:pathweight}
,\end{align}
for trajectories initialized in the steady state $p_i(0) = p_i^s$. The entropy production rate \eqref{eq:intro:sigma} can then be written as a ratio of path weights for $\gamma$ and its time reverse $\widetilde{\gamma}(t) = \gamma(T - t)$,
\begin{align}
    \sigma = \frac{1}{T} \Braket{\ln \frac{P[\gamma]}{P[\widetilde{\gamma}]}}
.\end{align}

\subsection{Coarse graining: Observed transitions and currents on some edges} \label{sec:coarse-graining}

We now assume that only directed transitions $(ij)$ and their reverse $(ji)$ along some edges $ij$ in the network can be observed, whereas the remaining edges and states are hidden to an external observer.
Since determining $\sigma$ via Eq. \eqref{eq:intro:sigma} requires knowing all transition rates, methods to obtain lower bounds on $\sigma$ from observed data alone are desirable.

Let $N_{ij}$ denote the number of directed transitions $(ij)$ from state $i$ to state $j$ during the observation interval $[0,T]$. The accumulated empirical current along this edge is $N_{ij} - N_{ji}$. More generally, an antisymmetric set of increments
$q_{ij}=-q_{ji}$ defines the empirical current up to time $T$ as $J = Q/T$, where
\begin{equation}
    Q :=\sum_{ij} q_{ij} N_{ij}
    \label{eq:intro:accumulated-current}
\end{equation}
is the total accumulated current up to this time. The current $J$ is visible within the coarse-grained description if $q_{ij} = 0$ on all hidden edges. In the steady state, $\braket{N_{ij}} = T p_i^s k_{ij}$ can be used to take the average of Eq. \eqref{eq:intro:accumulated-current} as
\begin{equation}
    \braket{J} = \sum_{i<j} q_{ij}j_{ij}, \qquad \braket{Q} =T \braket{J}.
    \label{eq:mean-current-rate}
\end{equation}
The finite-time TUR states that the mean and variance of any current $J$ can be used to define an operationally accessible quantity $\sigmatur(J)$ that bounds the steady-state entropy-production rate from below in the form
\begin{equation}
    \sigmatur(J)
    := \frac{2 \braket{J}^2}{T \operatorname{Var} J}
    = \frac{2 \braket{Q}^2}{T \operatorname{Var} Q} \leq \sigma
    \label{eq:intro:tur-estimator}
.\end{equation}
The observed-transition framework shifts the focus from currents to the statistics of two consecutive observed transitions $I = (ij)$ followed by $J = (kl)$ on visible edges with Markov states $i,j,k,l$ and the waiting time $t$ between these events. Given sufficient statistics, we can determine the steady-state rate of transitions $I$, $\pi_I = p_i^sk_{ij}$ as well as the joint distribution
\begin{equation}
    \psi_{I \to J}(t) = P(J, t|I)
\end{equation}
that after an observed transition $I$ the next visible transition $J$ occurs after time $t$. We also define the reverse of a transition to be the microscopic reverse of its states, e.g., $\widetilde{I} = (ji)$ for $I = (ij)$. These quantities can be used to define a coarse-grained entropy production rate \cite{vdm22, haru22}
\begin{equation}
    \sigmabl = \sum_{I,J \text{ visible}} \int_0^\infty dt \, \pi_I \psi_{I \to J}(t) \ln \frac{\psi_{I \to J}(t)}{\psi_{\widetilde{J} \to \widetilde{I}}(t)} \leq \sigma
    \label{eq:intro:bl-estimator}
,\end{equation}
which constitutes a lower bound on the entropy production rate $\sigma$. Waiting-time distributions of the form $\psi_{I \to J}(t)$ with transitions $I = (ij)$, $J = (kl)$ can be calculated from the underlying network via
\begin{equation}
    \psi_{(ij) \to (kl)}(t) = p_k(t|p_j(0) = 1) k_{kl}
    \label{eq:intro:bl-absorbing}
,\end{equation}
where $p_k(t|p_j(0) = 1)$ denotes the probability distribution of finding the system in state $k$ at time $t$ after initializing it in state $j$ at time $0$ and observing no other visible transitions between time $0$ and $t$.

\section{The CGTUR: A tightened thermodynamic uncertainty relation for coarse-grained multicyclic processes}
\label{sec:cgtur}

In driven multicyclic systems, an obstacle to saturating the TUR is that not all currents are accessible, which limits the quality of TUR-based entropy production estimators $\sigmatur(J)$. In this section, we establish $\sigmacgps(J)$ as a bound on $\sigmatur$ that explicitly utilizes the information that only some currents are available for observation to obtain a tighter estimate $\sigmatur(J) \leq \sigmacgps \leq \sigma$, which is referred to as the CGTUR in this work. The bound is compared to related results in the literature and is illustrated in a simple example.

\subsection{Main result and electrical-network interpretation}
The main result of this section is the bound
\begin{equation}
    \sigmatur(J) \leq \sigmacgps := 2 \sum_{i < j} R_{ij} I_{ij}^2
    \label{eq:cgtur:mainres} 
,\end{equation}
which applies to all visible currents $J$. We recall from Eq. \eqref{eq:intro:traffic} that $R_{ij} = 1/(p^s_i \kij + p^s_j \kji)$ is the inverse traffic. The current-like quantity $I_{ij}$ depends on the coarse graining and has the following characterizing properties:
\begin{enumerate}
    \item $I_{ij}$ is antisymmetric, $I_{ij} = - I_{ji}$, and satisfies Kirchhoff's current law $\sum_j I_{ij} = 0$.
    \item If the edge connecting states $i$ and $j$ is visible, $I_{ij}$ coincides with the physical current $j_{ij}$. 
    \item $I_{ij}$ satisfies a minimization principle: Among all configurations satisfying the previous two properties, $I_{ij}$ is the configuration that minimizes the quadratic functional in Eq. \eqref{eq:cgtur:mainres}.
\end{enumerate}
These properties have several important consequences. First, $I_{ij}$ can be interpreted as a hypothetical steady state current that is consistent with the physical current through observed edges and the network topology, but its exact value may differ along hidden edges. Second, the physical current $j_{ij}$ itself satisfies properties $1$ and $2$, so property $3$ implies $\sigmacgps \leq 2 \sum_{i<j} R_{ij} j_{ij}^2 =: \sigmaps$, where $\sigmaps$ is the pseudo-entropy production rate \cite{shir21}. Equality is achieved in a network in which all edges are visible. As a consequence of $\sigmaps \leq \sigma$ \cite{shir21}, Eq. \eqref{eq:cgtur:mainres} is a refinement of the TUR in the sense of Eq.~\eqref{eq:intro-bound}. Third, if $j_{ij} = 0$ on all observed edges, $I_{ij} = 0$ is a valid choice. In this case $\sigmacgps = 0$ even if the underlying process is not in equilibrium itself, i.e., even if $\sigma > 0$. Thus, the CGTUR captures the fact that TUR estimators $\sigmatur(J)$ become trivial at stalling. Eq. \eqref{eq:cgtur:mainres} also illustrates that all TUR-based entropy estimators vanish at least quadratically around apparent equilibrium, even if large hidden cycle currents exist.

Fourth and most importantly for a practical illustration, properties $1$-$3$ are structurally identical to Thomson's principle for electrical networks with sources of fixed currents $I_{ij} = j_{ij}$ at visible edges. Thus, $\sigmacgps/2$ in Eq. \eqref{eq:cgtur:mainres} can be interpreted as the dissipated power in the electric network with resistances $R_{ij}$ and Ohm's law is satisfied at all hidden edges. This allows us to evaluate $\sigmacgps$ as 
\begin{align}
    \frac{\sigmacgps}{2} = \sum_{\substack{i < j \\ \mathrm{visible}}} R_{ij} I_{ij}^2 + \sum_{\substack{\mathrm{contracted} \\ \mathrm{edge\,} e }} R_{e}^{\mathrm{eff}} I_{e}^2
    \label{eq:cgtur:mainres-contracted} 
\end{align}
in terms of effective resistances $R^{\mathrm{eff}}_e$ on edges $e$ that result from the contraction of hidden edges using the known rules for resistors in parallel and in series. Note that the second sum in Eq. \eqref{eq:cgtur:mainres-contracted} and therefore $\sigmacgps$ is not directly operationally accessible. Thus, $\sigmacgps$ itself is not primarily an estimator of $\sigma$ but rather an upper bound on the precision of visible currents as discussed in the introduction. An illustration for a four-state network together with the electrical network analogy is given below in Fig. \ref{fig:fourstate}. For completeness, we also give a short proof of Ohm's law from Thomson's principle in Appendix \ref{app:thomson}.

\subsection{Sketch of the derivation and discussion of related results}

The result Eq. \eqref{eq:cgtur:mainres} is derived from the Cramer-Rao inequality, which can be used to derive TURs and other physically insightful relations as introduced in Refs. \cite{dech18b, hase19a, dech18a}. The derivation is sketched here, with the details given in Appendix \ref{app:technical}.
The main idea is to design a suitable virtual perturbation $P^\theta[\gamma]$ of the path weight $P[\gamma] = P^0[\gamma]$ of a microscopic trajectory $\gamma$ of length $T$ and then apply the Cramer-Rao inequality in the form
\begin{equation}
  \left( \left.\partial_\theta \braket{Q}_\theta\right|_{\theta=0} \right)^2 \leq \Var(Q)\,\mathcal{I}
  \label{eq:cgtur:path-cramer-rao}
.\end{equation}
The bracket $\braket{\cdot}^\theta$ denotes expectation values with respect to the virtual path weight $P^\theta[\gamma]$, whereas $Q[\gamma]$ is, for now, an arbitrary observable. The quantity $\mathcal{I}$ is the Fisher information 
\begin{equation}
    \mathcal{I} \equiv \lim_{\theta \to 0} \frac{2}{\theta^2} \Braket{\ln \frac{P^\theta\left[\gamma\right]}{P^0\left[\gamma\right]}}^\theta
    \label{eq:cgtur:fisher}  
,\end{equation}
which can be understood as an infinitesimal Kullback-Leibler divergence between the unperturbed and perturbed path weight. 
To obtain Eq. \eqref{eq:cgtur:mainres} from Eq. \eqref{eq:cgtur:path-cramer-rao}, two additional steps are required. 
First, the perturbation is designed to be sensitive to a particular class of observables, e.g., time-integrated currents $Q$. To prove the steady-state TUR, Eq. \eqref{eq:intro:tur-estimator}, the choice is typically a scaling of all microscopic, time-averaged currents $J = Q/T$ in the form 
\begin{equation}
    \left.\partial_\theta \braket{J}_\theta\right|_{\theta=0} = \braket{J}
    \label{eq:cgtur:scaling} 
.\end{equation}
Second, the term $\mathcal{I}$ is bounded by a physically meaningful quantity like entropy production or a kinetic term. To obtain the strongest bound possible from Eq. \eqref{eq:cgtur:path-cramer-rao}, we minimize $\mathcal{I}$ by optimizing over all virtual dynamics consistent with the desired scaling \eqref{eq:cgtur:scaling}. Imposing \eqref{eq:cgtur:scaling} for all currents $J$ at fixed, $\theta$-independent stationary distribution characterizes the pseudo-entropy production rate \cite{shir21}
\begin{equation}
    \sigmaps = 2 \sum_{i < j} R_{ij} j_{ij}^2 = \frac{2}{T} \min_{\substack{\theta\textrm{-dynamics}\\ \mathrm{Eq. } \eqref{eq:cgtur:scaling} \mathrm{\,for\,all\,} J}} \mathcal{I}
    \label{eq:cgtur:pseudo-ep}
,\end{equation}
which satisfies $\sigmatur(J) \leq \sigma^{\mathrm{ps}} \leq \sigma$. If, however, not every current $J$ can be observed, it suffices to impose Eq. \eqref{eq:cgtur:scaling} only for the smaller set of visible currents $J$, which is a looser constraint and therefore results in a smaller overall minimum. The minimization over all eligible $\mathcal{I}$ gives the result Eq. \eqref{eq:cgtur:mainres}, 
\begin{equation}
    \frac{2}{T} \frac{\braket{J}^2}{\Var J} \leq 2 \sum_{i < j} R_{ij} I_{ij}^2 = \frac{2}{T} \min_{\substack{\theta\textrm{-dynamics}\\ \mathrm{Eq. } \eqref{eq:cgtur:scaling} \mathrm{\,for\,visible\,} J}} \mathcal{I}  =: \sigmacgps
    \label{eq:cgtur:mainres-in-proof}
.\end{equation}
It is important to stress the conceptual difference between the bound \eqref{eq:cgtur:mainres-in-proof} and the TUR. While the latter applies to any steady-state current $J$, the former is tighter but applies only to visible currents. We briefly discuss the relation of Eq. \eqref{eq:cgtur:mainres-in-proof} to similar inequalities in the literature. These bounds form a hierarchy that trades generality for tightness (Table \ref{tab:overview}). 

\begin{figure}[t]
    \centering
    \includegraphics[scale=1]{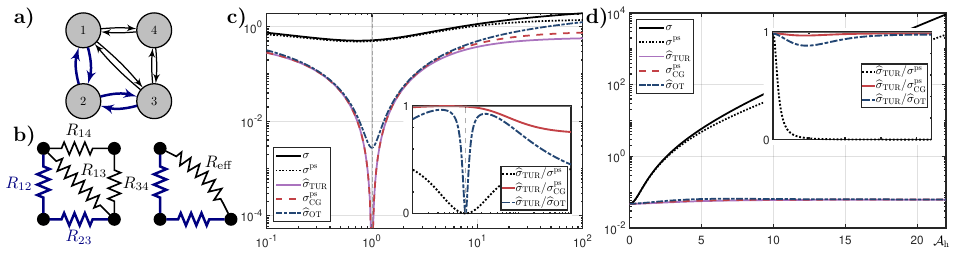}
    \caption{Illustration of the CGTUR in a partially observed four-state Markov network.
a) Transitions along the edges $12$ and $23$ are observed, leaving the cycle $1\to4\to3\to1$ hidden.
b) The resistor analogy of this network. With $R_{ij}=(p_i^s k_{ij}+p_j^s k_{ji})^{-1}$, the hidden edge $13$ and the hidden path $1\to4\to3$ form parallel branches, resulting in $R_{\mathrm{eff}} = \left(1/R_{13} + 1/(R_{14}+R_{34}) \right)^{-1}$.
c) and d) The TUR estimator $\sigmatur$ and the observed-transition estimator $\sigmabl$ are compared to $\sigma$, the pseudo-entropy production rate $\sigmaps$ and $\sigmacgps$, introduced in Eq. \eqref{eq:cgtur:mainres}. Insets show the quality factors $\sigmatur/\sigmaps \leq 1$, $\sigmatur/\sigmacgps \leq 1$ and $\sigmatur/\sigmabl$, which does not exceed $1$ in the depicted parameter range. Panel c) depicts a sweep of rate $k_{23}$ across stalling conditions for $k_{23} = 1$ at fixed $k_{14} = k_{43} = k_{31} = 2$, whereas panel d) sweeps the cycle affinity $\mathcal A_{\mathrm h}$ with $k_{14}=k_{43}=k_{31}=e^{\mathcal A_{\mathrm h}/3}$ at fixed $k_{23} = 2$. All remaining nonzero rates are set to unity. Estimators and transition rates are in units of inverse time. Numerical details are given in
Appendix~\ref{app:numerical:fourstate}.}
    \label{fig:fourstate}
\end{figure}

In the context of Eq. \eqref{eq:cgtur:mainres-in-proof}, the question arises whether a perturbation achieves equality in the Cramer-Rao bound \eqref{eq:cgtur:path-cramer-rao}, a question related to ``hyperaccurate'' currents that achieve the tightest TUR bounds \cite{busi19, busi22}. This question was answered in Ref. \cite{utsu24}, revealing that for a given current variable $J$ equality in Eq. \eqref{eq:cgtur:path-cramer-rao} can be attained in the long-time limit if $\theta$-dependent occupation probabilities are allowed. In Appendix \ref{app:technical:equality} we sketch an alternative direct derivation within the present framework by employing martingale methods similar to the independently developed framework in the recent Ref. \cite{vu26}. On a technical level, the minimization that characterizes the CGTUR, Eq. \eqref{eq:cgtur:mainres-in-proof}, optimizes the virtual dynamics over hidden currents, which places the bound between the pseudo-entropy production bound (that does not optimize over currents) and the equality reported in Ref. \cite{utsu24} (that requires optimizing over occupation responses in addition to hidden currents). The resulting hierarchy of bounds $\sigmatur(J) \leq \sigmacgps \leq \sigmaps$ is reminiscent of the contraction principle from large deviation theory. 

There are also related results which study the rate function of an observable current utilizing large deviation theory. Ref. \cite{pole16} also utilizes an optimization over cycle currents to improve on the TUR, which results in a bound that is typically looser than Eq. \eqref{eq:cgtur:mainres-in-proof} far from equilibrium, but restricts the entire rate function rather than just the second cumulant. A large-deviation theory analogue of bounds in terms of suitable auxiliary $\theta$-dynamics that have to satisfy continuity has also been developed in Ref. \cite{bara18b} to establish bounds on the rate function in periodically driven systems. In the context of this large-deviation framework, the CGTUR \eqref{eq:cgtur:mainres} can be understood as a specialization of the general approach of Ref. \cite{bara18b} to the situation of visible and hidden currents in a partially visible Markov network.

\begin{table}[h]
    \centering
    \caption{\label{tab:overview}
    Relation of the CGTUR, Eq. \eqref{eq:cgtur:mainres}, to bounds in the literature. From top to bottom, bounds become tighter but more specific, imposing the scaling \eqref{eq:cgtur:scaling} on fewer currents. Rows 1 and 2: The TUR and pseudo-entropy production bound are valid for all currents. Row 3: The result \eqref{eq:cgtur:mainres} assumes a subset of visible currents and minimizes over unobserved ones, which leads to the characterization via Thomson's principle. Row 4: Restricting to a single current $J = \sum_{ij} q_{ij} N_{ij}/T$, it is possible to find a virtual $\theta$-dynamics that establishes the equality between $\sigmatur(J)$ and the Fisher information $\mathcal{I}$ up to a factor and therefore saturates the Cramer-Rao bound \eqref{eq:cgtur:path-cramer-rao} for $T \to \infty$. These results and their derivations within the Fisher-information framework are compared in detail in Appendix \ref{app:technical}.}
    \begin{tabular}{llll}
    \toprule
    Bound on $\sigmatur(J)$ & Scaling $\left.\partial_\theta \braket{J}_\theta\right|_{\theta=0} = \braket{J}$ for & Response optimized over & Finite $T$? \\
    \midrule
    $\sigma$: TUR \cite{bara15, ging16} & All currents $j_{ij}$ & $t_{ij}$ (optional) & Yes \cite{piet17, horo17} \\
    $\sigmaps$: Pseudo-EP \cite{shir21} & All currents $j_{ij}$  & $t_{ij}$ & Yes \\
    $\sigmacgps$: Eq. \eqref{eq:cgtur:mainres} & Currents $j_{ij}$ of visible edges $(ij)$  & $t_{ij}$, invisible $j_{ij}$ & Yes \\
    $\sigmatur(J)$: Equality \cite{utsu24} & One current $\braket{J} = \sum_{i<j} j_{ij} q_{ij}$ & $t_{ij}$, all other $j_{ij}$, $p_i$  & No \\
    \bottomrule
    \end{tabular}
\end{table}

\subsection{Numerical illustration}

The CGTUR \eqref{eq:cgtur:mainres} and related bounds are illustrated numerically in the four-state network of Fig.~\ref{fig:fourstate}\,a), which is assumed to be in the stationary state. Transitions along the edges $12$ and $23$ are observed, so the cycle $1\to4\to3\to1$ remains completely hidden. In this particular topology, the visible stationary currents coincide, $j_{12}=j_{23}=\braket{J}$. The representation with resistors in Fig.~\ref{fig:fourstate}\,b) is an illustration of the resistor analogy described above. Calculating the effective resistance $R_{\mathrm{eff}} = \left[ R_{13}^{-1}+(R_{14}+R_{34})^{-1} \right]^{-1}$ of the hidden edges yields
\begin{equation}
    \sigmacgps = 2\braket{J}^2 \left(R_{12}+R_{23}+R_{\mathrm{eff}}\right) \leq 2 \sum_{i < j} R_{ij} j_{ij}^2 = \sigmaps
    \label{eq:fourstate:cgpseudo}
.\end{equation}

Figure~\ref{fig:fourstate}\,c) varies the single visible rate $k_{23}$ with all other rates fixed and fixed nonzero affinity $\mathcal{A}_{\mathrm h} = \ln [(k_{14}k_{43}k_{31})/(k_{41}k_{34}k_{13})] = 3\ln2$ of the hidden cycle. Stalling of the visible current $\braket{J} = 0$ is achieved for $k_{23}=1$, where the CGTUR $\sigmacgps$ correctly captures that the TUR estimator $\sigmatur$ vanishes and the quality factor $\sigmatur/\sigmacgps$ remains finite. In contrast, $\sigma$, $\sigmaps$ and $\sigmabl$ remain positive due to the nonvanishing hidden cycle current. In particular, the TUR can nearly saturate the coarse-grained precision bound $\sigmacgps$ while recovering only an arbitrarily small fraction of the total dissipation. The estimator $\sigmabl$ is able to infer the underlying nonequilibrium conditions even at stalling conditions due to the time-reversal asymmetry contained in the waiting-time distributions \cite{vdm22, haru22}. Figure~\ref{fig:fourstate}\,d) increases the hidden-cycle affinity $\mathcal{A}_{\mathrm h}$ by accelerating the three forward transitions $1\to4$, $4\to3$, and $3\to1$ while the remaining rates are fixed. Increasing the hidden affinity strongly increases the hidden cycle current, $\sigma$, and $\sigmaps$, whereas the estimators $\sigmatur$ and $\sigmabl$ and the CGTUR bound $\sigmacgps$ appear to remain bounded. Intuitively, $\sigmacgps$ does not scale extensively with increasing cycle currents because the minimization in Eq. \eqref{eq:cgtur:mainres-in-proof} minimizes over hidden cycle currents. In both scenarios the shape of $\sigmatur$ as a function of the varied parameter is better captured by $\sigmacgps$ than by $\sigmaps$ or $\sigma$. Model parameters and numerical methods are detailed in Appendix~\ref{app:numerical:fourstate}.

It is also worth noting that a naive example with a large hidden cycle affinity as depicted in Fig. \ref{fig:fourstate} d) does not suffice to produce an example with $\sigmatur/\sigmabl > 1$. This question warrants the more systematic investigation conducted in the next section.

\section{When can the TUR estimator beat the observed-transition estimator?}
\label{sec:tur-vs-bl}

In this section, we collect regimes in which $\sigmatur(J) \leq \sigmabl$ can be proved, combining known results with a proof of this inequality is satisfied to leading order near equilibrium. We then discuss the design of an example so that it can violate this inequality before constructing this model explicitly.

\subsection{Simple criteria for $\sigmatur(J) \leq \sigmabl$}
\label{sec:tur-vs-bl:regimes}

There are several conditions under which the observed-transition estimator of entropy production cannot perform worse than a TUR-based estimator. The first and fourth conditions are novel results, whereas the second and third conditions recall known results. 
\begin{enumerate}
    \item \emph{Universally near equilibrium---} We can establish $\sigmatur(J) \leq \sigmabl$ to lowest order in an expansion near equilibrium. This result holds true both in the long-time limit and in finite time. The detailed formulation and proof are given in Appendix \ref{app:near-eq} and utilize the Fisher information and martingale methods explained in Appendix \ref{app:technical}.
    \item \emph{Far from apparent equilibrium---} Far from equilibrium, the TUR is typically a loose bound. One way to formulate a quantitative statement is via the kinetic uncertainty relation $\sigmatur \leq 2 \mathcal{A}$ \cite{garr17, terl18}, where $\mathcal A := \sum_{i < j} t_{ij}$ is the total dynamical activity. Thus, if $\mathcal\sigmabl>2\mathcal A$, i.e., if the observed irreversibility is large relative to the intrinsic timescale, the observed-transition estimator necessarily outperforms the TUR.
    \item \emph{No hidden cycles---} If removing all observed transitions from the network removes all cycles, we have $\sigmabl = \sigma$ and therefore $\sigmabl \geq \sigmatur(J)$ for any current $J$ if there are no hidden cycles. This has been proved in Ref. \cite{vdm22} and includes a single observed edge in a unicyclic system \cite{haru22, vdm22} as a special case.
    \item \emph{The CGTUR is bounded by the observed-transition estimator---} As a consequence of the result of Sec. \ref{sec:cgtur}, if $\sigmacgps \leq \sigmabl$ is satisfied, no TUR-based estimator can outperform $\sigmabl$ either. Since we have the inequalities $\sigmacgps \leq \sigmaps \leq 2 \mathcal{A}$, Condition 4 is less restrictive and therefore stronger than Condition 2.
\end{enumerate}
In Appendix \ref{app:near-eq}, we also prove that 
\begin{equation}
    \sigmatur(J;T) \leq \sigmacgps \leq \sigmabl
\end{equation}
to lowest order near equilibrium, which implies that Condition 4 implies Condition 1.

\subsection{Guiding principles for a counterexample}

The criteria in Sec. \ref{sec:tur-vs-bl:regimes} guide the construction of a counterexample featuring $\sigmabl < \sigmatur$. The most immediate insights come from conditions 1 and 3: The system cannot be near equilibrium and needs at least one hidden cycle, which would suggest a network topology at least as complex as the four-state network of Fig.~\ref{fig:fourstate}. The counterexample reported in Ref. \cite{gu26} has indeed been found in this topology, but as already seen in Fig.~\ref{fig:fourstate}\,d) simply increasing the affinity of the hidden cycle while fixing the other transition rates remains insufficient. Either Condition 2 or Condition 4 also implies that a naive application of large thermodynamic forces, which causes large visible dissipation $\sigmabl$ in a network with fixed kinetic scales, would not produce a counterexample either. Thus, if the goal is to produce an arbitrarily strong violation $\sigmatur/\sigmabl \geq C$ for any constant $C > 0$, a four-state topology might be too limited: One way to obtain greater flexibility in designing a suitable far-from-equilibrium limit is to increase the number of states, which has the additional benefit that narrow waiting-time distributions that produce precise currents can be designed.

\begin{figure}[t]
    \centering
    \includegraphics[scale=1]{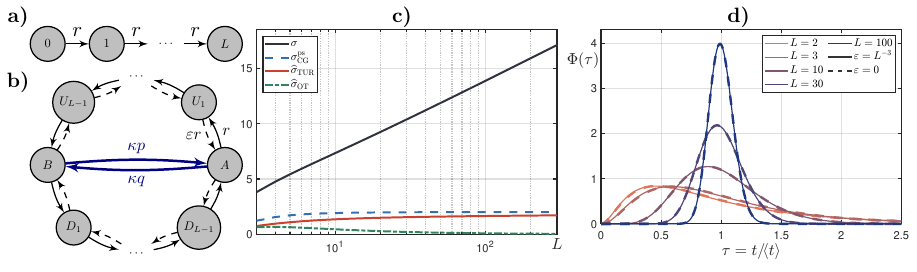}
    \caption{An explicit network in which the TUR estimator exceeds the observed-transition estimator by an arbitrarily large factor.
a) A unidirectional track of $L$ transitions with equal rate $r$. The waiting time until arrival in state $L$ after initialization in state $0$ has relative variance $1/L$ (cf. Eq. \eqref{eq:tur-vs-bl:relative-var}).
b) The network used for the counterexample comprises $2 L$ states. Two hidden tracks resembling those in a) with $L$ edges and $L-1$ internal states each connect states $A$ and $B$. The states are also connected by a pair of observed transitions, parametrized with transition rates $\kappa p$ for $+ = B\to A$ and $\kappa q$ for $- = A\to B$, with $p+q=1$. Forward and backward rates along the hidden cycle with a total of $2 L$ state are $r$ and $\varepsilon r$, respectively.
c) The entropy-production rate $\sigma$, its estimators $\sigmabl$ and $\sigmatur$ and the CGTUR bound $\sigmacgps$ are depicted for the counterexample of Sec. \ref{sec:tur-vs-bl:numerical}, with scaling given by \eqref{eq:counterexample:numerical-scaling} and fixed $r=1$. $\sigma$ grows logarithmically in $L$, whereas $\sigmatur$ and $\sigmacgps$ approach $2 r$ and $\sigmabl$ tends to zero.
d) Conditional waiting-time densities $\Phi(\tau)$ versus $\tau=t/\!\braket{t}$ for $L=2, 3,10,30,100$, with colors progressing from bright red to dark blue. The waiting-time distribution $\Phi(\tau)$ is proportional to $\psi_{+ \to +}(t)$ and $\psi_{- \to -}(t)$  (cf. Eq. \eqref{eq:counterexample:conditional-wtd}) but uses a rescaled time argument $\tau = t/\!\braket{t}$. Solid curves use $\varepsilon_L=L^{-3}$ (Sec. \ref{sec:tur-vs-bl:numerical}); dashed curves depict the analytically tractable case $\varepsilon=0$ case (Sec. \ref{sec:tur-vs-bl:analytical}), with all other transition rates unchanged.}
    \label{fig:counterexample}
\end{figure}

This heuristic can be formulated precisely: A classic result of Markov chain theory states that if a system is initialized in a particular state $0$ in a Markov network with $L$ interconnected states and an additional absorbing state, then the most accurate distribution of arrival times to this absorbing state is given by a system as illustrated in Fig.~\ref{fig:counterexample}\,a) with track-like topology \cite{aldo87}. In this system, the time $T_L$ until arriving in state $L$ after initialization in state $0$ is the sum of $L$ independent exponentially distributed waiting times with rate $r$, which is known as the Erlang distribution \cite{erla17, aldo87}. It is easy to check $\braket{T_1} = 1/r$ and $\Var{T_1} = 1/r^2$ and therefore
\begin{equation}
    \frac{\Var{T_L}}{\braket{T_L}^2} = \frac{1}{L}
    \label{eq:tur-vs-bl:relative-var}
,\end{equation}
which suggests the use of a topology with long tracks to construct a narrow waiting-time distribution between two visible transitions to obtain small relative current fluctuations and therefore a large TUR estimate. Incorporating a long hidden track into a topology with a hidden cycle motivates the topology depicted in Fig. \ref{fig:counterexample}\,b). The visible transition connects antipodal points on a cycle comprising $2 L$ states, and we expect to see the strongest counterexamples in a suitable $L \to \infty$ limit. Additionally, we will see below that the symmetry of this arrangement is beneficial to cause waiting-time contributions to $\sigmabl$ to vanish. Section \ref{sec:tur-vs-bl:analytical} discusses an analytically tractable example with this topology but with infinite entropy production rate. Numerical approximations with finite $\sigma$ are explored thereafter in Sec. \ref{sec:tur-vs-bl:numerical}.

\subsection{Analysis of the counterexample}
\label{sec:tur-vs-bl:analytical}

The network of Fig.~\ref{fig:counterexample}\,b) has two independent cycles and a single pair of observed transitions between states $A$ and $B$ with respective rates $\kappa p$ and $\kappa q$. Forward and backward transition rates along the hidden cycle are parametrized as $r$ and $\eps r$, respectively. The network is assumed to be in the steady state. The entropy production rate $\sigma$ and its observed-transition estimator $\sigmabl$ can be expressed as a function of the visible current $\braket{J} = \kappa(p^s_B p- p^s_A q)$ as
\begin{align}
    \sigma & = \braket{J} \ln \frac{p}{q} + r (1 - \eps) \ln \frac{1}{\eps} \\
    \sigmabl & = \braket{J} \ln \frac{p}{q}
    \label{eq:tur-vs-bl:sigma}
.\end{align} 
The design of the network ensures that waiting-time contributions vanish by symmetry. We can use Eq. \eqref{eq:intro:bl-absorbing} to conclude 
\begin{equation}
    \frac{\psi_{+ \to +}(t)}{\psi_{- \to -}(t)} = \frac{\kappa p \cdot p_{B}(t|p_A(0) = 1)}{\kappa q \cdot p_{A}(t|p_B(0) = 1)} = \frac{p}{q}
,\end{equation}
where $+$ and $-$ denote the transitions $(BA)$ and $(AB)$, respectively.
Appendix \ref{app:numerical:analytical} derives $\braket{J}$ and the steady-state occupation probabilities. The result is
\begin{align}
    p_A^s = \frac{\kappa p + \gamma_L}{L(\kappa + 2 \gamma_L)}, \quad p_B^s = \frac{\kappa q + \gamma_L}{L(\kappa + 2 \gamma_L)}, \quad \braket{J} = \frac{\gamma_L}{L(\kappa + 2 \gamma_L)} \kappa(p - q)
    \label{eq:tur-vs-bl:p-and-j}
,\end{align}
with $\gamma_L = r (1 - \eps) (1 + \eps^L)/(1 - \eps^L)$.

The estimator $\sigmatur$ is more difficult to evaluate. In the remainder of this section, we consider the long-time limit and set $\varepsilon = 0$, in which case we can proceed with analytical calculations. Although $\sigma$ is infinite in this setting, $\sigmabl$ and $\sigmatur$ remain finite for given nonzero $p, q$ and finite $L$. To proceed, we introduce $m = p - q$ and $D = \lim_{T\to\infty}\operatorname{Var}(Q_T)/T$, which can be obtained from an analytical calculation utilizing the renewal properties of states $A$ and $B$ (see Appendix \ref{app:numerical:analytical} for details). In the case $\kappa \gg r$ we obtain the relatively simple form
\begin{equation} 
    \sigmatur = \frac{2\braket{J}^2}{D} \simeq \frac{ 2rm^2 }{ L(1-m^2)+m^2 }
    \label{eq:tur-vs-bl:exact-variance}
.\end{equation}
In the limit of $r, L \to \infty$ at constant $r/L$, in which the travel time along the hidden tracks approaches a constant with zero variance, the TUR estimator approaches the constant $\sigmatur \to 2(r/L)m^2/(1 - m^2)$, which can be made arbitrarily high for fixed $m$ as long as the ratio $r/L$ is chosen suitably.

To present this argument and the comparison to $\sigmabl$ more formally, we first take the limit $\kappa/r\to\infty$ at fixed $L$ and $m = p - q$ and introduce the constant bias $b := \ln(p/q) >0$, so that $m=\tanh(b/2)$.
Together with $J\to rm/L$ and \eqref{eq:tur-vs-bl:sigma}, Eq.~\eqref{eq:tur-vs-bl:exact-variance} gives
\begin{equation}
    \frac{\sigmatur}{\sigmabl} \longrightarrow \frac{2Lm}{b[L(1-m^2)+m^2]} = \frac{\sinh b/b}{1+\sinh^2(b/2)/L}.
    \label{eq:tur-vs-bl:ratio-fast-visible}
\end{equation}
Next, we increase $L$ and $r$ at fixed mean traversal time $\tau:=L/r$ through the hidden tracks. In this limit, the variance of this traversal time vanishes, whereas the estimators for the mean entropy production become
\begin{equation}
    \sigmatur\longrightarrow (\cosh b-1)/\tau, \qquad
    \sigmabl\longrightarrow b\tanh(b/2)/\tau.
\end{equation}
This yields the limit
\begin{equation}
    \lim_{\substack{L\to\infty\\r/L=1/\tau}}
    \lim_{\kappa/r\to\infty}
    \frac{\sigmatur}{\sigmabl}
    =\frac{\sinh b}{b}
    \label{eq:counterexample:unbounded-ratio}
,\end{equation}
which is finite for every fixed bias $b = \ln(p/q)$ but can be made arbitrarily large. Therefore, we can obtain $\sigmatur>C\sigmabl$ for any prescribed factor $C>0$ by first choosing a sufficiently large finite bias $b$ and then sufficiently large finite $L$ and $\kappa/r$.

Before concluding this section, we evaluate the pseudo-entropy-production rate $\sigmaps$ and its coarse-grained counterpart $\sigmacgps$ introduced in Sec. \ref{sec:cgtur}, which provides another way to understand how the estimators scale. For $\varepsilon=0$, the traffic on the observed edge is 
\begin{equation*}
    t_{\mathrm{vis}} = \kappa(p p_B^s+q p_A^s) = \frac{\kappa(2\kappa pq+r)}{L(\kappa+2r)}
.\end{equation*}
On each of the $L$ upper-track edges, both current and traffic equal $rp_A^s$; on each lower-track edge, they equal $rp_B^s$. In the electrical resistance analogy of Sec. \ref{sec:cgtur}, the series resistances of the two
hidden tracks are $R_U=L/(rp_A^s)$ and $R_D=L/(rp_B^s)$. The tracks connect the same states $A$ and $B$, so we can use $p_A^s+p_B^s=1/L$ to calculate their effective parallel resistance $R_{\mathrm{hid}}^{\mathrm{eff}} = \left(R_U^{-1}+R_D^{-1}\right)^{-1} = \frac{L^2}{r}$. We therefore obtain the expressions
\begin{align}
    \sigma^{\mathrm{ps}} = 2r+\frac{2\braket{J}^2}{t_{\mathrm{vis}}}, \quad \text{and} \quad \sigma_{\mathrm{CG}}^{\mathrm{ps}} = 2\braket{J}^2\left( \frac{1}{t_{\mathrm{vis}}}+\frac{L^2}{r} \right)
    \label{eq:counterexample:cg-pseudo-ep}
.\end{align}
In the limit $\kappa/r\to\infty$ considered above, we have $t_{\mathrm{vis}} \to \infty$ and $J\to rm/L$, which yields
\begin{equation}
    \sigma^{\mathrm{ps}}\simeq 2r,
    \qquad
    \sigma_{\mathrm{CG}}^{\mathrm{ps}}\simeq 2rm^2.
    \label{eq:counterexample:pseudo-fast}
\end{equation}
In particular, $\sigmatur$ and $\sigmacgps$ vanish for $m \to 0$ even though the physical hidden currents and the pseudo-entropy production remain nonzero. Comparing Eq.~\eqref{eq:counterexample:pseudo-fast} to Eq. \eqref{eq:tur-vs-bl:exact-variance}, we find
\begin{equation}
    \frac{\widehat{\sigma}_{\mathrm{TUR}}}
         {\sigma_{\mathrm{CG}}^{\mathrm{ps}}} 
    \simeq \frac{1}{L(1-m^2)+m^2},
    \qquad
    \frac{\sigma_{\mathrm{CG}}^{\mathrm{ps}}}
         {\widehat{\sigma}_{\mathrm{OT}}}
    \simeq \frac{2Lm}{\ln(p/q)} = \frac{L \tanh(b/2)}{b/2}
    \label{eq:counterexample:cg-comparison}
\end{equation}
in this limit. These ratios will be helpful in the next section to identify a scaling of the parameters $m, L, \eps, \kappa, r$ in which we have $\sigmatur/\sigmabl \to \infty$ at finite $\sigma$ and positive $\eps$.

\subsection{Numerical illustration for finite entropy production rate}
\label{sec:tur-vs-bl:numerical}

The previously constructed divergence of $\sigmatur/\sigmabl$ persists for sufficiently small positive backward rates and therefore for networks with a finite entropy production rate. For fixed parameters $L,\kappa,r,p,q$, the mean current, its variance and therefore also $\sigmatur$ and $\sigmabl$ depend continuously on $\varepsilon$. To illustrate this extension to finite entropy production explicitly, we fix $r$ and choose
\begin{equation}
    \varepsilon_L=L^{-3},
    \qquad
    \frac{\kappa_L}{r}=L^3,
    \qquad
    m_L=1-\frac{1}{2L\ln L}
    \label{eq:counterexample:numerical-scaling}
.\end{equation}
The choice of $m_L$ also determines $q_L=1/(4L\ln L)$, $p_L=1-q_L$ and $b_L:=\ln(p_L/q_L) = \ln(4L\ln L-1)$.
Intuitively, this particular scaling of $m_L$ is chosen to approach strong driving on the visible edge fast enough such that $L(1-m_L^2)\to0$ so that the TUR estimator does not approach zero for large $L$ (cf. \eqref{eq:tur-vs-bl:exact-variance}), but still slow enough to control the bias $b_L$ that enters $\sigmabl$ by ensuring $b_L/L\to0$. Using \eqref{eq:counterexample:cg-comparison}, we can see that this scaling is also consistent with a TUR estimator that approaches the upper bound $\sigmacgps$ and a divergent ratio $\sigmacgps/\sigmabl \simeq 2Lm_L/b_L \to \infty$.

Figure~\ref{fig:counterexample}\,c) shows an explicit illustration of the numerical results for $r=1$. The entropy production rate and its estimators are depicted as a function of $L$ for the dynamics satisfying the scaling \eqref{eq:counterexample:numerical-scaling}. The long-time current variance used to evaluate $\sigmatur$ is obtained from a Poisson equation using the formalism described in Appendix \ref{app:technical:equality}. Details on the numerical calculation are given in Appendix~\ref{app:numerical:counterexample}.
The total entropy-production rate
\begin{equation}
    \sigma(L) = 3r (1-L^{-3}) \ln L + \sigmabl \sim3r\ln L,
    \label{eq:counterexample:numerical-ep}
\end{equation}
grows logarithmically in $L$ and therefore appears asymptotically linear in the semilogarithmic plot of Figure \ref{fig:counterexample}.
The remaining curves are consistent with the large-$L$ behaviour suggested by the irreversible limit $\varepsilon \to 0$
\begin{equation}
    \sigmatur
       \simeq\frac{2r}{1+1/\ln L},
    \qquad
    \sigmacgps\simeq2r,
    \qquad
    \sigmabl\simeq\frac{rb_L}{L}
,\end{equation}
explaining why $\sigmatur$ and its upper bound $\sigmacgps$ approach the constant $2r$ asymptotically. The observed-transition estimator tends to zero, consistent with the predicted divergence
\begin{align*}
    \sigmatur/\sigmabl \sim 2L/\ln(4L\ln L) \to \infty
.\end{align*}
Inspection of Figure \ref{fig:counterexample} also reveals that for large $L$ none of the estimators capture the divergence of $\sigma(L)$. More concretely, even the better-performing estimator $\sigmatur$ performs poorly for $L \to \infty$, which we can confirm from $\sigmatur/\sigma(L) \sim2/(3\ln L) \to 0$. Thus, the TUR increasingly outperforms the observed-transition estimator for increasing $L$ but at the same time recovers a fraction of the total entropy production that decreases to zero.

To corroborate the intuition that the relatively good performance of $\sigmatur$ as an estimator is due to precise currents and first-passage distributions through the hidden channels, we depict the waiting-time distributions between successive forward transitions in Figure~\ref{fig:counterexample}\,d). More precisely, we calculate the conditional waiting-time density between two consecutive observed transitions of the same sign and express it in terms of the dimensionless time $\tau=t/\!\braket{t}$ as
\begin{equation}
    \Phi(\tau) := \frac{\braket{t}\,\psi_{+\to+}(\tau \cdot \braket{t})}
         {\int_0^\infty\psi_{+\to+}(t)\,dt} = \frac{\braket{t}\,\psi_{-\to-}(\tau \cdot \braket{t})}
         {\int_0^\infty\psi_{-\to-}(t)\,dt},
    \label{eq:counterexample:conditional-wtd}
\end{equation}
where $\braket{t} =\int_0^\infty t\,\psi_{+\to+}(t)\,dt/\int_0^\infty\psi_{+\to+}(t)\,dt$ is the conditional mean waiting time. By construction, normalization $\int_0^\infty\Phi(\tau)\,d\tau=1$ and unit mean $\int_0^\infty\tau\Phi(\tau)\,d\tau=1$ are ensured. The curves are depicted both for the finite-$\varepsilon_L$ case and for the case of $\varepsilon=0$, and increasingly concentrate around $\tau = 1$ with relative width of order $L^{-1/2}$. Note that the waiting-time distributions are not required to evaluate $\sigmabl$ due to the symmetry $\psi_{+\to+}(t) = (p/q) \psi_{-\to-}(t)$.

\section{Concluding perspectives}
\label{sec:discussion}

In the context of thermodynamic inference and estimation of entropy production, two questions have to be distinguished. The first question is whether an estimator for entropy production, e.g., the TUR, is tight or close to saturation. The second question is whether this estimator outperforms other estimators of entropy production that utilize the same observables. The present study shows that these questions do not have the same answer in general: An explicit example demonstrates that the factor $\sigmatur/\sigmabl$ can be made arbitrarily large, but $\sigmatur$ itself only captures a minuscule fraction of the actual dissipation $\sigma$.

We have also seen in Section \ref{sec:tur-vs-bl} that $\sigmatur$ \cite{bara15, ging16} performs better than the transition-based estimator $\sigmabl$ \cite{haru22, vdm22} only in very specific situations. One may therefore wonder whether the operationally accessible observation $\sigmatur(J) > \sigmabl$ itself can be used to infer that the dissipation $\sigma$ is much higher than either of the two estimators. Unfortunately, it is not possible to turn this insight into a bound of the form $\sigma/\sigmatur(J) \geq C$ for a nontrivial factor $C > 1$: One can construct a bipartite model that combines the example of Sec. \ref{sec:tur-vs-bl:numerical} with a second independent and fully observed direction (e.g. an asymmetric random walk near equilibrium) in which the TUR estimator approaches the entropy production rate of this subsystem as closely as desired. If the entropy production of this subsystem is much higher than that of the subsystem comprising the counterexample, a situation with $\sigma/\sigmatur(J) \to 1$ can be constructed.

On a more general note, the mechanism behind the counterexample is also related to the different assumptions that the estimators $\sigmabl$ and $\sigmatur(J)$ make about the hidden dynamics. Estimators like $\sigmabl$ utilize that the physical time-reversal operation is known at both the coarse-grained and microscopic level \cite{degu24, dieb25} and that the physical entropy production is a Kullback-Leibler divergence between the microscopic original and time-reversed processes. However, they do not specify the microscopic dynamics, e.g., they do not assume that the underlying system is a discrete Markov network. In contrast, estimators like the TUR explicitly use that the underlying process is a continuous-time Markov jump process. Thus, the TUR can utilize the inherent difficulty of designing precise currents or first-passage times from exponential waiting-time distributions and their convolutions \cite{erla17, aldo87}. Conversely, if one gradually changes the residence-time distributions within a state from an exponential distribution to a narrower shape, it is possible to violate the TUR \cite{shir17, erte22}, whereas estimators like $\sigmabl$ remain valid in such semi-Markov models. Ultimately, inferring entropy production involves a fundamental trade-off: Stronger assumptions on the hidden system can yield tighter bounds, but at the cost of robustness or applicability across model classes.

Another remark can be made about quantitative limits of thermodynamic inequalities in general. Both this work on thermodynamic inference and recent work on non-conservative optimal transport \cite{dech26, vdm26} illustrate that extreme cases of an inequality -- arbitrarily strong violation or saturation -- can be realized in very specific topologies that require a careful scaling of different parameters. Such a configuration is hard to find in a ``scatter plot'' in which transition rates are randomly sampled in a fixed network topology with few states. These recent results highlight the crucial role that topology plays when understanding the usefulness and limitations of different methods for thermodynamic inference and can be expected to gain additional relevance in actual physical systems, as these systems typically feature specific and potentially complex topologies.

A promising route for future work in thermodynamic inference is to investigate what kinetic and topological insights can be obtained from the TUR and other methods that have mostly focused on the inference of entropy production. For example, a precise current indicates not only large dissipation, but also suggests the presence of hidden kinetic structures like the chains of Fig. \ref{fig:counterexample}\,a), which are capable of producing narrow first-passage distributions \cite{aldo87}. In this sense, the example of Sec. \ref{sec:tur-vs-bl} shows that the TUR can unveil topological aspects that remain invisible in the observed-transition framework. Thus, deepening affinity- and topology-dependent aspects of inference from the TUR as explored in, e.g., Ref. \cite{bara15a, piet16} seems promising. The CGTUR, which optimizes over inaccessible cycle currents but maintains the network structure through current conservation, is a possible starting point for future studies. For the observed transition framework, a systematic approach to inferring affinity and topology has already been developed in Refs. \cite{vdm22, maie25}. It is therefore expected that inference from the TUR offers complementary insights into entropy production, hidden topology, affinities, and other structural information.

\section*{Acknowledgments}
I thank Keiji Saito  and Andreas Dechant for valuable discussions and the latter also for a critical reading of the manuscript. I also thank Julius Degünther for fruitful discussions. During the preparation of this manuscript, the author used ChatGPT 6.3 to support code generation and enhance human-written text. The author reviewed, validated and critically assessed all AI-assisted outputs and takes full responsibility for the content of the manuscript. The author was supported by JSPS KAKENHI Grant No. 25KF0238 and JSPS Research Fellowship No. P25761.

\begin{appendices}
\section{Thomson's principle for electrical networks with fixed currents}
\label{app:thomson}

Thomson's principle for electrical networks (first proved in Ref. \cite{maxw73}, for a modern network-theory account see, e.g. Refs. \cite{norr97, lyon17}) states that in a network of resistors with fixed voltage sources the physically realized configuration of currents that obeys Ohm's law can be equivalently characterized as the current configuration that minimizes the dissipated power under the constraint that continuity (Kirchhoff's current laws) is satisfied. Here, we use the corresponding formulation with prescribed currents on selected edges and give a brief proof for completeness.

In an electrical network with currents $I_{ij}$ flowing from $i$ to $j$ along edges with resistance $R_{ij}$, the dissipated power is given by $\mathcal{P} = \sum_{i<j} R_{ij} I_{ij}^2$. Current conservation at vertex $i$ can be written as $\sum_j I_{ij} = 0$, whereas a fixed current at edge $(ij)$ can be written as $I_{ij} = j_{ij}$ with fixed $j_{ij}$. These constraints can be incorporated into the minimization problem
\begin{align}
    \mathcal{L} = \frac{1}{2} \sum_{i < j} R_{ij} I_{ij}^2 - \sum_{ij\,\mathrm{fixed}} \lambda_{ij} (I_{ij} - j_{ij}) - \sum_i \phi_i \left( \sum_j I_{ij} \right)
\end{align}
with Lagrange multipliers $\phi_i$ and $\lambda_{ij}$, which has been rescaled by a factor $1/2$ for convenience. The optimal solution satisfies
\begin{align}
    0 = \frac{\partial \mathcal{L}}{\partial I_{ij}} = R_{ij} I_{ij} - (\phi_i - \phi_j)
    \label{eq:app_thomson:deriv}
\end{align}
at edges $(ij)$ with unconstrained currents. Identifying $\phi_i$ as the voltage at $i$, we see that unconstrained currents satisfy Ohm's law $I_{ij} = (\phi_i - \phi_j)/R_{ij}$. 

As a consequence, the usual rules to calculate the effective resistance of resistors in parallel and in series apply at edges with unconstrained currents. For example, consider two pathways from state $i$ to state $j$, which might comprise multiple resistances in series but neither edges with fixed currents nor additional branching points. For a current $I$ flowing into state $i$, continuity implies $I = I_1 + I_2$ for the currents $I_1$ and $I_2$ along these pathways. Using Eq. \eqref{eq:app_thomson:deriv}, we see that the effective resistance $R^{\mathrm{eff}}$ between states $i$ and $j$ satisfies
\begin{align*}
     I R^{\mathrm{eff}} = U = \phi_i - \phi_j = I_1 \sum_{(ij) \in \mathrm{path\,} 1} R_{ij} = I_2 \sum_{(ij) \in \mathrm{path\,} 2} R_{ij} = I_1 R_1 = I_2 R_2
,\end{align*}
where $R_1$ and $R_2$ denote the total resistance along paths 1 and 2, respectively. An elementary calculation recovers the well-known expression $R^{\mathrm{eff}} = R_1R_2/(R_1 + R_2) = (1/R_1 + 1/R_2)^{-1}$.

\section{Details on the derivation of the CGTUR}
\label{app:technical}

Here, we derive Eq. \eqref{eq:cgtur:mainres} and discuss the optimization of the underlying Cramér–Rao bound. Our derivation is based on an expansion of the known expression for $\Braket{\ln \frac{P^\theta\left[\gamma\right]}{P^0\left[\gamma\right]}}^\theta$ for small $\theta$ and is equivalent to the reasoning based on a time-discretization in Ref. \cite{dech18b}. The finite-time calculation in Section \ref{app:technical:equality} employs the construction of a martingale that is characterized by the solution of a suitable Poisson equation, Eq. \eqref{eq:app:cgtur:u-poisson-eq}, that parallels the similar and independently developed framework in the recent Ref. \cite{vu26}.

\subsection{Fisher information for a family of virtual $\theta$-dynamics}

We consider a Markov jump process with path weight $P[\gamma] = p_{\gamma(0)} P[\gamma|\gamma_0]$ initialized in the not necessarily stationary distribution $P(\gamma(0) = i) = p_i^{\mathrm{ini}}$ with transition rates $k_{ij}$ (cf.  Eq. \eqref{eq:intro:pathweight}). We compare this path weight to $P^\theta[\gamma]$ with transition rates $k_{ij}^\theta$ initialized in $P(\gamma(0) = i) = p^{\mathrm{ini}, \theta}_{i}$. We assume $k_{ij}^\theta = 0 \Leftrightarrow k_{ij} = 0$. The Kullback-Leibler divergence between these two path weights has the well-known form (see, e.g., Refs. \cite{aram15, kais17, dech18a})
\begin{equation}
    \Braket{\ln \frac{P^\theta\left[\gamma\right]}{P^0\left[\gamma\right]}}^\theta = \int_0^T dt \sum_i p_i^\theta(t) \left[ \sum_{j \neq i} \left( k_{ij}^\theta \ln \frac{k_{ij}^\theta}{k_{ij}}  - k_{ij}^\theta + k_{ij} \right) \right] + D_{KL}(p^{\mathrm{ini}, \theta}||p^{\mathrm{ini}})
,\end{equation}
where $D_{KL}(p^{\mathrm{ini}, \theta}||p^{\mathrm{ini}}) = \sum_i p^{\mathrm{ini}, \theta}_i \ln [p^{\mathrm{ini}, \theta}_i/p^{\mathrm{ini}}_i]$ is the Kullback-Leibler divergence of the initial distributions. Assuming that the physical process at $\theta = 0$ is initialized in the steady state, we substitute the ansatz $p^{\mathrm{ini}}_i = p^s_i$, $p^{\mathrm{ini}, \theta}_i = p_i^s + \theta \tilde{p}_i$ and $k_{ij}^\theta = k_{ij} (1 + \theta Z_{ij})$ into the previous equation and expand to second order in $\theta$ to obtain
\begin{equation}
    \mathcal{I}(\{Z_{ij}\}, \{ \tilde{p}_i \}) = T \sum_{ij} p_i^s k_{ij} Z_{ij}^2 + \sum_i \frac{\tilde{p}_i^2}{p_i^s}
    \label{eq:app:cgtur:fisher1}
.\end{equation}
The perturbed process is a genuine continuous-time Markov jump process described by the master equation, Eq. \eqref{eq:intro:master}. In particular, the perturbed dynamics will in general describe a relaxation process of the form $p_i^\theta(t) = p_i^s + \theta \tilde{p}_i (t) + O(\theta^2)$, and is not stationary a priori. To first order, the currents $j_{ij}^\theta(t)$ relate to the stationary currents $j_{ij}$ of the unperturbed process via
\begin{equation}
    \partial_\theta|_{\theta = 0} j^\theta_{ij}(t) = \partial_\theta|_{\theta = 0} \left( p_i^\theta(t) k_{ij}^\theta - p_j^\theta(t) k_{ji}^\theta \right) = p_i^s k_{ij} Z_{ij} - p_j^s k_{ji} Z_{ji} + \tilde{p}_i(t) k_{ij} - \tilde{p}_j(t) k_{ji}
    \label{eq:app:cgtur:scaling}
.\end{equation}
In the following sections, we will consider different choices of perturbations $Z_{ij}$ and $\tilde{p}_i$, each of which will be optimal in a specific sense. 

\subsection{Derivation of the CGTUR and comparison to pseudo-entropy production}
\label{app:technical:derivation}

The goal of this section is to obtain relations that are alid for finite observation times in the stationary state. It is therefore useful to impose the following two properties on the virtual $\theta$-dynamics:
\begin{enumerate}
    \item The Fisher information \eqref{eq:app:cgtur:fisher1} scales linearly in time. This is ensured by choosing the original stationary state as the initial distribution, i.e., $p_i^{\theta}(0) = p_i^s$ or equivalently $\tilde{p}_i = 0$. 
    \item The response \eqref{eq:app:cgtur:scaling} is time-independent. This is satisfied if $\tilde{p}_i(t)$ does not depend on $t$, i.e., if the perturbed dynamics is initialized in its respective stationary state $p_i^\theta(0) = p_i^{\theta, s}$.
\end{enumerate}
The second condition is necessary because the first condition alone does not guarantee that the perturbed dynamics is also stationary. Taken together, the conditions imply that the stationary state of the original dynamics should remain the stationary state of the perturbed process, $p_i^{\theta, s} = p_i^{s}$. As a consequence,
\begin{equation}
    \sum_j j_{ij}^\theta = 0
    \label{eq:app:cgtur:aux0}
\end{equation}
has to be satisfied for a scaling of the microscopic current $j_{ij}^\theta$ of the form
\begin{equation}
    I_{ij} \overset{!}{=} \partial_\theta|_{\theta = 0} j^\theta_{ij} = p^s_i k_{ij} Z_{ij} - p^s_j k_{ji} Z_{ji}
    \label{eq:app:cgtur:aux1}
\end{equation}
characterized by the antisymmetric and time-independent parameters $I_{ij} = - I_{ji}$, where we note that Condition 2 has been used for Eq. \eqref{eq:app:cgtur:aux0}, whereas Condition 1 only enters in obtaining Eq. \eqref{eq:app:cgtur:aux1} from Eq. \eqref{eq:app:cgtur:scaling}. We can verify directly from $k_{ij}^\theta = k_{ij} (1 + \theta I_{ij}/t_{ij})$ and
\begin{align*}
    j_{ij}^\theta = p_i^s k_{ij} - p_j^s k_{ji} + \theta \left( p_i^s k_{ij} \frac{I_{ij}}{t_{ij}} - p_j^s k_{ji} \frac{I_{ji}}{t_{ij}}\right) = j_{ij} + \theta I_{ij}
\end{align*}
that satisfying Eq. \eqref{eq:app:cgtur:aux0} to leading order in $\theta$ is equivalent to $\sum_j I_{ij} = 0$, thus the parameters $I_{ij}$ themselves must satisfy Kirchhoff's current law.

A given set of $I_{ij}$ does not fully specify the parameters $Z_{ij}$, thus we have to identify the minimal Fisher information \eqref{eq:app:cgtur:fisher1} consistent with Eq. \eqref{eq:app:cgtur:aux1}. The following observation avoids solving the implied constrained minimization: We note the inequality
\begin{align*}
    I_{ij}^2 \leq \left( p^s_i k_{ij} + p^s_j k_{ji} \right) \left[ p^s_i k_{ij} Z_{ij}^2 + p^s_j k_{ji} Z_{ji}^2 \right]
,\end{align*}
which follows from interpreting the right-hand side of Eq. \eqref{eq:app:cgtur:aux1} as a dot product of the vectors $(\sqrt{p^s_i k_{ij}}, \sqrt{p^s_j k_{ji}})$ with $(\sqrt{p^s_i k_{ij}}Z_{ij}, - \sqrt{p^s_j k_{ji}}Z_{ji})$ to which the Cauchy-Schwarz inequality is applied. Equality is attained for antisymmetric $Z_{ij}$, which after substituting into Eq. \eqref{eq:app:cgtur:aux1} yields
\begin{equation}
    Z_{ij} = - Z_{ji} = \frac{I_{ij}}{p^s_i k_{ij} + p^s_j k_{ji}}
.\end{equation}
Thus, the minimal Fisher information satisfying the scaling Eq. \eqref{eq:app:cgtur:aux1} is given by
\begin{equation}
    \mathcal{I}(\{I_{ij}\}) = \min_{Z_{ij} | \mathrm{\,Eq.\,\eqref{eq:app:cgtur:aux1}}} \mathcal{I}(\{Z_{ij}\}) = \frac{T}{2} \sum_{ij} \frac{I_{ij}^2}{t_{ij}} = \frac{T}{2} \sum_{ij} R_{ij} I_{ij}^2
    \label{eq:app:cgtur:mainres-deriv}
.\end{equation}

The final step is to specify $I_{ij}$. As shown above, any antisymmetric choice that satisfies Kirchhoff's current law $\sum_j I_{ij} = 0$ is admissible. The choice $I_{ij} = j_{ij}$ satisfies these conditions, scales all currents by the same factor, and results in $\mathcal{I} = T \sigmaps/2$, with the pseudo-entropy production rate satisfying $\sigmaps \leq \sigma$ \cite{shir21}, which establishes the pseudo-entropy production and finite-time TUR within this approach. Imposing $I_{ij} = j_{ij}$ on only a subset of all currents results in a tighter bound. Within the interpretation of visible currents in a coarse-grained network adopted in the main text, we impose this relation on the subset of all visible currents. The tightest Cram\'er-Rao bound is obtained for the smallest Fisher information
\begin{align*}
    \sigmacgps := \frac{2}{T} \min_{I_{ij}}  \mathcal{I}(\{I_{ij}\}) = \min_{I_{ij}} \sum_{ij} R_{ij} I_{ij}^2
\end{align*}
where the minimization is understood over all scalings $I_{ij}$ that satisfy $I_{ij} = - I_{ji}$, $I_{ij} = j_{ij}$ on all visible edges and Kirchhoff's current law $\sum_j I_{ij} = 0$ at every vertex $i$. This proves Eq. \eqref{eq:cgtur:mainres} in the main text. The contracted result Eq. \eqref{eq:cgtur:mainres-contracted} follows from Eq. \eqref{eq:cgtur:mainres} through repeated application of the known rules for evaluating resistances in an electric network (cf. Thomson's principle in Appendix \ref{app:thomson}). 

\subsection{Asymptotic equality in the Cram\'er-Rao bound can be achieved with occupation responses}
\label{app:technical:equality}

In this section we establish that it is possible to find a virtual dynamics that satisfies equality in the Cram\'er-Rao inequality (cf. Eq. \eqref{eq:cgtur:path-cramer-rao})
\begin{equation}
  \left( \left. \partial_\theta \right|_{\theta=0} \braket{J} \right)^2 = \braket{J}^2 \leq \Var(J)\,\mathcal{I}
  \label{eq:app:cgtur:cramer-rao}
.\end{equation}
More precisely, fixing a particular steady-state current $\braket{J} = \sum_{i < j} j_{ij} q_{ij}$, the dynamics has the characterizing properties $\left.\partial_\theta \right|_{\theta=0} \braket{J} = \braket{J} = \alpha T \Var(J) + O(1/T)$ and $\mathcal{I} = T \alpha \braket{J} + O(1)$ for the same constant $\alpha$, from which equality in the Cram\'er-Rao bound follows in the long-time limit. It is worth emphasizing that the virtual dynamics differs for different currents $\braket{J}$ and is therefore more specific than the dynamics of the previous section.
The crucial conceptual difference to the previous section is that we allow for nontrivial first-order occupation responses $p_i^{\theta}(0) = p_i^s + \theta \tilde{p}_i + O(\theta^2)$ but retain the ansatz that the perturbed dynamics is initialized in its steady state, $p_i^{\theta}(0) = p_i^{\theta, s}$, i.e., we relax Condition 1 of Section \ref{app:technical:derivation}. Incorporating occupation responses utilizes the insight that incorporating state functions can significantly sharpen TUR-like bounds \cite{dech21}.

Let us consider a state function $u_i$. In the steady state, we have $\sum_{ij} u_i j_{ij} = 0$, thus a modified current $\bar{J} = \bar{Q}/T$ defined via $\bar{Q} = \sum_{i j} N_{ij} \bar{q}_{ij}$ with weights $\bar{q}_{ij} = q_{ij} + u_j - u_i$ has the same steady-state average, $\braket{\bar{J}} = \sum_{i < j} j_{ij} \bar{q}_{ij} = \braket{J}$. We now assume the existence of a state function $u_i$ (which we prove below in Section \ref{app:technical:poisson}) with the characterizing property
\begin{equation}
    \sum_{j \neq i} k_{ij} (u_j - u_i) = \left( \sum_{jk} p_j^s k_{jk} q_{jk} \right) - \sum_{j \neq i} k_{ij} q_{ij} 
    \label{eq:app:cgtur:u-poisson-eq}
\end{equation}
and the normalization $\sum_i p_i^s u_i = 0$. For this particular $u_i$ satisfying Eq. \eqref{eq:app:cgtur:u-poisson-eq}, we have
\begin{equation}
    \sum_{j \neq i} k_{ij} \bar{q}_{ij} = \braket{J}
    \label{eq:app:cgtur:q-bar-independent-increment}
\end{equation}
for every state $i$, which follows directly from Eq. \eqref{eq:app:cgtur:u-poisson-eq} and is stronger than equality of the averages $\braket{\bar{J}} = \braket{J}$. Intuitively, the state function $u_i$ compensates the original weights $q_{ij}$ so that the expected increment in $\bar{J}$ does not depend on the current state. If we define the accumulated current $\bar{Q} = \sum_{ij} \bar{q}_{ij} N_{ij}$ and assume that the system is currently in state $i$, we can verify
\begin{equation}
    \braket{d \bar{Q} |i} = \sum_{j \neq i} \bar{q}_{ij} \braket{d N_{ij}|i} = \sum_{j \neq i} k_{ij} \bar{q}_{ij} dt + O(dt^2) = \braket{J} dt + O(dt^2)
    \label{eq:app:cgtur:q-increment}
\end{equation}
since the expected number of transitions $(ij)$ is $\braket{d N_{ij}|\gamma(t) = i} = k_{ij} dt + O(dt^2)$. On the stochastic level, $\bar{Q}$ and $Q$ differ by only a state function, so for a microscopic trajectory $\gamma$ defined in the interval $[0,t]$ we have $\bar{Q} = Q + u_{\gamma(t)} - u_{\gamma(0)}$. The purpose of defining $\bar{Q}$ is that $\Var{\bar{Q}}$ can be computed more easily than $\Var{Q}$, as we will see in the following. Since Eq. \eqref{eq:app:cgtur:q-increment} establishes that the increment $d \braket{\bar{Q}}$ does not depend on the state, the random variable $M_t$ defined as
\begin{equation}
    M_t = \bar{Q} - \braket{J} t
\end{equation}
is a martingale \cite{rold23} (see Ref. \cite{fuh00} for a rigorous derivation in a discrete-time setting). Intuitively, this means that for any past trajectory $\gamma$ prior to $t$ the expected increment $d M_t = M_{t + dt} - M_t$ in $[t,t+dt]$ is zero, which can be seen from Eq. \eqref{eq:app:cgtur:q-increment} and the Markov property,
\begin{equation}
    \braket{d M_t|\gamma} = \braket{d M_t|\gamma(t)} = \braket{d \bar{Q} |\gamma(t)} - \braket{J} dt = 0
    \label{eq:app:cgtur:martingale-property}
.\end{equation}
As a consequence of the martingale property, the variance of $M_t$ is the sum over the variances of its uncorrelated increments. For self-containedness, we sketch the calculation without using this language: The variance $\Var{M_t} = \braket{M_t^2} = \int \braket{d(M_t^2)}$ can be evaluated using $d(M_t^2) = (M_t + dM_t)^2 - M^2_t = 2 M_t dM_t + (dM_t)^2$ together with
\begin{align}
    \braket{M_t dM_t} & = \sum_\gamma P[\gamma] M_t[\gamma] \braket{d M_t|\gamma(t)} = 0 \\
    \braket{(dM_t)^2} & = \sum_i p_i(t) \braket{(dM_t)^2|i} = \sum_i p_i^s \left( \sum_{j \neq i} k_{ij} \bar{q}_{ij}^2 \right) dt + O(dt^2)
.\end{align}
The last line follows from stationarity, $p_i(t) = p_i^s$ and an explicit evaluation of $\braket{(dM_t)^2|i}$ similar to Eq. \eqref{eq:app:cgtur:q-increment}: A transition $i \to j$ occurs with probability $k_{ij} dt + O(dt^2)$ and contributes $(dM_t)^2 = \bar{q}_{ij}^2$, whereas terms involving the deterministic current $\braket{J} t$ lead to contributions of order $O(dt^2)$. In total, we have
\begin{align}
    \Var{M_T} = T \sum_{ij} p_i^s k_{ij} \bar{q}_{ij}^2
    \label{eq:app:cgtur:finite-time-variance}
\end{align}
for the finite-time variance up to time $T$, because the dynamics is initialized in its stationary distribution. 
Since $M_T$ differs from $\bar{Q}$ by only a deterministic term and from $Q$ by only an additional state function with variance of order $\Var{(u_{\gamma(T)} - u_{\gamma(0)})} = O(1)$, we have
\begin{align}
    D_J := \lim_{T \to \infty} \frac{\Var{Q}}{T} = \lim_{T \to \infty} \frac{\Var{M_T}}{T} = \sum_{ij} p_i^s k_{ij} \bar{q}_{ij}^2
    \label{eq:app:cgtur:scaled-variance}
\end{align}
for the scaled variance $D_J = \lim_{T \to \infty} \Var{Q}/T = \lim_{T \to \infty} T \Var{J}$. Comparing this simple expression for the variance in the long-time limit to the Fisher information, Eq. \eqref{eq:app:cgtur:fisher1}, suggests the choice
\begin{equation}
    Z_{ij} = \alpha \bar{q}_{ij} = \alpha \left( q_{ij} + u_j - u_i \right)
    \label{eq:app:cgtur:dynamics-equality}
\end{equation}
for the rate perturbations $Z_{ij}$ with a scalar constant $\alpha$ determined below. The occupation responses are fixed by imposing stationarity on the perturbed dynamics, so that the current response $\partial_\theta \braket{J}$ given by Eq. \eqref{eq:app:cgtur:scaling} is time-independent, but the explicit form of $\tilde{p}_i$ is not needed. Let us now verify that this choice satisfies the scaling condition $\partial_\theta|_{\theta = 0} \braket{J} = \braket{J}$. Using Eq. \eqref{eq:app:cgtur:scaling}, the response of $\braket{J}$ can be rewritten as 
\begin{equation}
    \partial_\theta \braket{J} = \sum_{ij} p_i^s k_{ij} Z_{ij} q_{ij} + \sum_{ij} \tilde{p}_i k_{ij} q_{ij}
    \label{eq:app:cgtur:equality-j-scaling}
.\end{equation}
Let us now evaluate the second term in this expression. We assume that the initial distribution $p_i^\theta = p_i^s + \theta \tilde{p}_i + O(\theta^2)$ is the stationary distribution of the perturbed process (Condition 2 in Section \ref{app:technical:derivation}). Differentiating the stationarity condition $\sum_j j_{ij}^\theta = 0$ yields
\begin{equation}
    0 = \sum_j (\tilde{p}_i k_{ij} - \tilde{p}_j k_{ji}) + \sum_j \left( p_i^s k_{ij} Z_{ij} - p_j^s k_{ji} Z_{ji}\right)
.\end{equation}
We multiply this equation by $u_i$ and sum over $i$ to obtain
\begin{align*}
    0 & = \sum_{ij} \tilde{p}_i k_{ij} u_i - \sum_{ij} \tilde{p}_j k_{ji} u_i + \sum_{ij} p_i^s k_{ij} Z_{ij} u_i - \sum_{ij} p_j^s k_{ji} Z_{ji} u_i \\
    & = \sum_{i} \tilde{p}_i \left[ \sum_{j \neq i} k_{ij} (u_i - u_j) \right] + \sum_{ij} p_i^s k_{ij} Z_{ij} (u_i - u_j)
\end{align*}
after relabeling indices. We can use Eq. \eqref{eq:app:cgtur:u-poisson-eq} for the term in square brackets. Thus
\begin{align*}
    0 = - \sum_{i} \tilde{p}_i \left( \sum_{jk} p_j^s k_{jk} q_{jk} \right) + \sum_{ij} \tilde{p}_i k_{ij} q_{ij} + \sum_{ij} p_i^s k_{ij} Z_{ij} (u_i - u_j)
\end{align*}
which can be recast as $\sum_{ij} \tilde{p}_i k_{ij} q_{ij} = \sum_{ij} p_i^s k_{ij} Z_{ij} (u_j - u_i)$ after noting that the first term vanishes because $\sum_i \tilde{p}_i = 0$ and the term in brackets does not depend on $i$. Substituting into Eq. \eqref{eq:app:cgtur:equality-j-scaling} and using $Z_{ij} = \alpha \bar{q}_{ij}$, we obtain
\begin{align}
    \partial_\theta|_{\theta = 0} \braket{J} & = \sum_{ij} p_i^s k_{ij} Z_{ij} \left( q_{ij} + u_j - u_i \right) = \alpha \sum_{ij} p_i^s k_{ij} \bar{q}_{ij}^2 \\
    & =  \alpha D_J = \braket{J}
    \label{eq:app:cgtur:equality-j-scaling-result}
.\end{align}
Specifying $\alpha = \braket{J}\!/D_J$, we have therefore shown $\partial_\theta|_{\theta = 0} \braket{J} = \braket{J}$, i.e., that the dynamics defined by Eq. \eqref{eq:app:cgtur:dynamics-equality} scales the current as desired. Comparing this result to Eq. \eqref{eq:app:cgtur:cramer-rao}, we therefore confirm $\braket{J} = \alpha D_J$ in the long-time limit. Similarly, we can also confirm that in the long-time limit $\mathcal{I}$ differs from $\braket{J}$ only by a factor: Substituting Eq. \eqref{eq:app:cgtur:dynamics-equality} into Eq. \eqref{eq:app:cgtur:fisher1}, we obtain 
\begin{align}
    \mathcal{I} = T \braket{J} \alpha + \sum_i \frac{\tilde{p}_i^2}{p_i^s} = T \frac{\braket{J}^2}{D_J} + \sum_i \frac{\tilde{p}_i^2}{p_i^s}
,\end{align}
where we have used Eq. \eqref{eq:app:cgtur:equality-j-scaling-result} for the last equality. In the long-time limit, we therefore have
\begin{align}
    \lim_{T \to \infty} \frac{2 \mathcal{I} }{T} = \lim_{T \to \infty} \frac{2 \braket{J}^2}{T \Var{J}} = \lim_{T \to \infty} \sigmatur (J)
,\end{align}
which proves that the TUR-estimator $\sigmatur$ itself is, up to the factor of $2$, the rate of the Fisher information of a suitably designed virtual perturbation.

\subsection{Existence and uniqueness of the state function $u_i$}
\label{app:technical:poisson}

The previous section assumes the existence of a state function $u_i$ with the property Eq. \eqref{eq:app:cgtur:u-poisson-eq}. This equation can be written as
\begin{equation}
    (L u)_i = \sum_{j \neq i} k_{ij} (u_j - u_i) = \rho_i
    \label{eq:technical:poisson}
,\end{equation}
with a scalar function $\rho_i = \left( \sum_{jk} p_j^s k_{jk} q_{jk} \right) - \sum_{j \neq i} k_{ij} q_{ij}$ defined on each state $i$ and the matrix $L_{ij} = k_{ij} - (\sum_{k \neq i} k_{ik}) \delta_{ij}$, which is the transpose of the generator. This discrete Poisson equation (cf. e.g. Ref. \cite{khod24}) has a solution unique up to an additive constant if the solvability condition
\begin{equation}
    \sum_i p_i^s \rho_i = 0 
\end{equation}
is met. The one-dimensional freedom amounts to a global constant shift and is fixed by the condition $\sum_i p_i^s u_i = 0$. This solvability criterion is a consequence of the key linear algebra theorem $(\text{Ker} (L^T))^\perp = \text{Im}(L)$ relating the image of the linear mapping $L$ to the orthogonal complement of the kernel of its transpose $L^T$.

It is worth pointing out that $u_i$ defined via Eq. \eqref{eq:technical:poisson} also emerges from the tilted generator approach as the first-order eigenvector correction. For given antisymmetric increments $q_{ij}$, define the (transposed) tilted generator $L_z$ as
\begin{equation}
    (L_z f)_i = \sum_{j \neq i} k_{ij} e^{z q_{ij}} f_j - (\sum_{j \neq i} k_{ij}) f_i = (L f)_i + z (L^{(1)} f)_i  + O(z^2)
,\end{equation}
with $(L^{(1)} f)_i = \sum_{j \neq i} k_{ij} q_{ij} f_j$. It is well-known that the dominant eigenvalue generates the long-time cumulants of the current defined by the increments $q_{ij}$. In particular, the largest eigenvalue satisfies $\lambda(z) = z \braket{J} + O(z^2)$. We denote the constant-ones column vector by $\mathbf{1} = (1, ..., 1)^T$ and assume an analytic dependence of the right eigenvector $r(z) = \mathbf{1} + zu + O(z^2)$ on $z$. Expanding the eigenvalue equation to first order
\begin{equation}
    \left(L + z L^{(1)} + O(z^2) \right) \left(\mathbf{1} + zu + O(z^2) \right) = \left(z \braket{J} + O(z^2) \right) \left(\mathbf{1} + zu + O(z^2) \right)
,\end{equation}
we obtain
\begin{equation}
    L u = \braket{J} \mathbf{1} - L^{(1)} \mathbf{1} = \rho
\end{equation}
at first order in $z$. Thus, Eq. \eqref{eq:technical:poisson} and its solution also emerge naturally within the tilted generator framework. Continuing the expansion to second order in $z$, the quadratic expression for the scaled variance, Eq. \eqref{eq:app:cgtur:scaled-variance}, can also be recovered within the known tilted-generator \cite{koza99, baie09c} and Drazin pseudoinverse \cite{flin10} frameworks.

\section{Observed transitions beat the TUR near equilibrium}
\label{app:near-eq}
In this section we prove $\sigmabl \geq \sigmatur(J)$ to leading order near equilibrium for any current $J = Q_T/T$ whose antisymmetric increments $q_{ij}$ are defined on visible edges only. We consider a smooth family of connected Markov jump processes with rates $k_{ij}^{\theta}$ on a network with fixed topology. We assume that for $\theta=0$ the dynamics is in equilibrium and that $k_{ij}^{\theta}$ is sufficiently smooth as a function of $\theta$. Note that unlike in the previous appendix the perturbation in $\theta$ now corresponds to an actual physical rather than a virtual perturbation. We write $\braket{\cdot}$ for expectation values taken at $\theta = 0$. If expectation values are taken for nonzero $\theta$, we highlight this parameter explicitly by writing $\braket{\cdot}_\theta$.

We will first derive the result in the long-time limit before extending it to finite trajectory length $T$ under the assumption that the dynamics is initialized in the steady state. The proof relies on a Cramer-Rao inequality applied on the level of the coarse-grained path weights, which is why we obtain bounds in terms of $\sigmabl$ rather than $\sigma$. The derivation in finite time uses the martingale construction from Section \ref{app:technical:equality}. In Section \ref{app:near-eq:cgtur-kl}, we derive the stronger result $\sigmatur(J;T,\theta) \leq \sigmacgps(\theta) \leq \sigmabl(\theta)+O(|\theta|^3)$ directly, which additionally uses the CGTUR and the Thomson principle.

\subsection{Proof in the long-time limit}
For given parameter $\theta$ and observation time $T$, let $P^\theta[\Gamma]$ denote the path weight of the coarse-grained trajectory $\Gamma$, which contains all visible transitions $I$ and their in-between waiting times. We denote the total irreversibility in the coarse-grained trajectory up to time $T$ as
\begin{equation}
    \hat{\Sigma}^\theta := D_{\rm KL}\!\left( P^\theta[\Gamma] \,\Vert\, P^\theta[\widetilde{\Gamma}] \right)
    \label{eq:app_a:finite-cgep}
.\end{equation}
The coarse-grained observed-transition estimator of the mean entropy production is then given by \cite{haru22,vdm22},
\begin{equation}
    \sigmabl(\theta) = \lim_{T\to\infty}\frac{\hat{\Sigma}^\theta}{T}.
    \label{eq:app_a:sigmabl}
\end{equation}

A visible current $J[\Gamma]$ is an antisymmetric function of $\Gamma$ satisfying $J[\widetilde{\Gamma}] = - J[\Gamma]$. Let us now assume a one-parameter family of coarse-grained path weights $P^\theta[\Gamma]$ that is in equilibrium for $\theta = 0$. To lowest nontrivial order in $\theta$, Eq. \eqref{eq:app_a:finite-cgep} can be expanded as 
\begin{align}
    \hat{\Sigma}^\theta & = D_{KL}\left( P^\theta[\Gamma] || P^\theta[\widetilde{\Gamma}] \right) \nonumber \\
    & = \frac{\theta^2}{2} \Braket{\left( \left. \partial_\theta \ln \frac{P^\theta[\Gamma]}{P^0[\Gamma]} \right|_{\theta = 0} - \left. \partial_\theta \ln \frac{P^\theta[\widetilde{\Gamma}]}{P^0[\widetilde{\Gamma}]} \right|_{\theta = 0} \right)^2}  + O(|\theta|^3)
    \label{eq:app_a:dkl-second-order}
.\end{align}
This can be seen from the expansion
\begin{align*}
    f(x) & \, \ln \frac{f(x)}{g(x)} = f(0) \ln \frac{f(0)}{g(0)} + x \left[ f'(0) \ln \frac{f(0)}{g(0)} + f(0) \left(  \frac{f'(0)}{f(0)} - \frac{g'(0)}{g(0)} \right) \right] \\ 
    & + \frac{x^2}{2} \left[   f''(0) \ln \frac{f(0)}{g(0)} + f(0) \left( \frac{f''(0)}{f(0)} - \frac{g''(0)}{g(0)} + \left( \frac{f'(0)}{f(0)} \right)^2 + \left( \frac{g'(0)}{g(0)} \right)^2 - 2 \frac{f'(0) g'(0)}{f(0) g(0)}  \right) \right] + O(x^3)
\end{align*}
after canceling the terms that vanish due to the near-equilibrium assumption $P^0[\Gamma] = P^0[\widetilde{\Gamma}]$ that corresponds to $f(0) = g(0)$ and normalization, e.g., $0 = \braket{ \left. \partial_\theta  P^\theta[\widetilde{\Gamma}] \right|_{\theta = 0}/P^0[\widetilde{\Gamma}]}$. It is convenient to define
\begin{align*}
    A[\Gamma] = \frac{\partial_\theta P^\theta[\Gamma] \left. \! \right|_{\theta = 0}}{P^0[\Gamma]} - \frac{ \partial_\theta P^\theta[\widetilde{\Gamma}] \left. \! \right|_{\theta = 0}}{P^0[\widetilde{\Gamma}]}
    = \partial_\theta \left[ \ln \frac{P^\theta[\Gamma]}{P^0[\Gamma]} - \ln \frac{P^\theta[\widetilde{\Gamma}]}{P^0[\widetilde{\Gamma}]} \right]_{\theta = 0}
,\end{align*}
whose information-theoretic interpretation is the projection of the score function $\partial_\theta \ln P^\theta[\Gamma]/P^0[\Gamma]$ onto the subspace of time-antisymmetric variables, i.e., the subspace visible to time-antisymmetric observables. We can then rewrite Eq. \eqref{eq:app_a:dkl-second-order} concisely as $\hat{\Sigma}^\theta = \theta^2 \braket{A[\Gamma]^2}\!/2 + O(|\theta|^3)$. This expression can be evaluated at $\theta = 0$ after differentiating twice with respect to $\theta$. Since the expression remains valid for arbitrary $T$, we can consider the long-time limit after dividing by $T$. The result is
\begin{equation}
    \lim_{T\to\infty} \frac{\braket{A[\Gamma]^2}}{T} = \sigmabl''(0)
    \label{eq:app_a:a-squared}
,\end{equation}
where the derivative is understood with respect to $\theta$. 

The score function can be used to express the response of any observable $Q[\Gamma]$ as a correlator of the form
\begin{align}
    \left. \partial_\theta \right|_{\theta = 0} \Braket{Q[\Gamma]}_\theta = \sum_{\Gamma} Q[\Gamma] \left. \partial_\theta P^\theta[\Gamma] \right|_{\theta = 0}  = \Braket{Q[\Gamma] \frac{\partial_\theta P^\theta[\Gamma] \left. \! \right|_{\theta = 0}}{P^0[\Gamma]}} = \Braket{Q[\Gamma] \left. \partial_\theta \ln \frac{P^\theta[\Gamma]}{P^0[\Gamma]} \right|_{\theta = 0}}
,\end{align}
but for an antisymmetric observable $J[\widetilde{\Gamma}] = - J[\Gamma]$ we have 
\begin{align}
    \left. \partial_\theta \right|_{\theta = 0} \Braket{J[\Gamma]}_\theta & = \frac{1}{2} \left. \partial_\theta \right|_{\theta = 0} \Braket{J[\Gamma] - J[\widetilde{\Gamma}]}_\theta = \frac{1}{2} \sum_{\Gamma} J[\Gamma] \left[ \partial_\theta P^\theta[\Gamma] - \partial_\theta P^\theta[\widetilde{\Gamma}] \right]_{\theta = 0} = \frac{1}{2} \Braket{J[\Gamma] A[\Gamma]}
.\end{align}
Note that $\braket{J}_\theta$ and therefore also its derivative are independent of $T$, because the process is initialized in its stationary state.

Comparing this result to Eq. \eqref{eq:app_a:a-squared} suggests to use the Cauchy-Schwarz inequality in the form
\begin{align}
    4 \left( \left. \partial_\theta \right|_{\theta = 0} \Braket{J[\Gamma]}_\theta \right)^2 = \Braket{J[\Gamma] A[\Gamma]}^2 \leq \Braket{A[\Gamma]^2} \Braket{J[\Gamma]^2}  = \bigl[T\Var_0(J)\bigr]\, \frac{\braket{A[\Gamma]^2}}{T}.
    \label{eq:app_a:aux}
\end{align}
To second order in $\theta$, the left-hand side is already an expression for the physical current $\braket{J}^2_\theta = \theta^2 \left. \left( \partial_\theta \right|_{\theta = 0} \Braket{J[\Gamma]} \right)^2 + O(|\theta|^3)$ since $\braket{J}$ vanishes in equilibrium for $\theta=0$. Taking the limit $\theta \to 0$ for finite $T$, we obtain 
\begin{align}
    4 \lim_{\theta\to0} \frac{\langle J\rangle_\theta^2}{\theta^2} \leq \bigl[T\operatorname{Var}_0(J)\bigr] \frac{\langle A[\Gamma]^2\rangle_0}{T} = \bigl[T\operatorname{Var}_0(J)\bigr] \lim_{\theta\to0} \frac{2\widehat{\Sigma}^{\theta}}{T\theta^2}.
    \label{eq:app_a:cauchy-schwarz} 
\end{align}
after using Eq. \eqref{eq:app_a:dkl-second-order} and Eq.~\eqref{eq:app_a:aux}. Let $D_J^{\text{eq}} := \lim_{T\to\infty}T\Var_0(J)$ denote the equilibrium value of the scaled variance defined in Eq.~\eqref{eq:app:cgtur:scaled-variance}. Taking $T\to\infty$ in
Eq.~\eqref{eq:app_a:cauchy-schwarz} then yields
\begin{equation}
    \frac{2\braket{J}^2_\theta}{D_J^{\text{eq}}} \leq \sigmabl + O(|\theta|^3).
    \label{eq:app_a:asymptotic-bound}
\end{equation}
Note that $D_J^\theta$ differs from the equilibrium value $D_J^{\text{eq}}$ only at order $O(|\theta|)$, therefore replacing $D_J^\theta$ by $D_J^{\text{eq}}$ changes the left-hand side only at order $|\theta|^3$, which establishes to quadratic order near equilibrium in the long-time limit that the observed-transition estimator for entropy production is at least as good as a TUR-estimator based on any current observable $J$. The proof can also be easily adjusted to multidimensional TURs \cite{dech18b}. It is worth noting that since only antisymmetry of $J[\Gamma]$ was used the proof holds for any time-antisymmetric observable, which will become relevant to prove the finite-time counterpart in the next section. 

\subsection{Proof for finite observation time $T$}

It remains to extend the comparison to finite observations of duration $T$. We use the martingale construction and Poisson equation from Appendices~\ref{app:technical:equality} and \ref{app:technical:poisson} evaluated for the equilibrium process at $\theta = 0$ with transition rates $k_{ij}^0$ and equilibrium distribution $p_i^\text{eq}$.
Since $\braket{J}=0$, the Poisson equation~\eqref{eq:technical:poisson} reduces to
\begin{equation}
    \sum_{j\ne i}k_{ij}^{0}(u_j-u_i) = -\sum_{j\ne i}k_{ij}^{0}q_{ij}, \qquad  \sum_i p_i^\text{eq} u_i=0,
    \label{eq:app_a:poisson}
\end{equation}
where $q_{ij}$ denotes the increments associated with the current $J$ and $u_i$ denotes the equilibrium Poisson solution. Following the construction of Appendix~\ref{app:technical:equality}, we use this state function to define the increments $\bar{q}_{ij}$  via
\begin{equation}
    \bar q_{ij}=q_{ij}+u_j-u_i
\end{equation}
to obtain the martingale
\begin{equation}
    M_T=\bar Q_T=Q_T + u_{\gamma(T)}-u_{\gamma(0)}
    \label{eq:app_a:martingale}
\end{equation}
with the useful property (cf. Eqs.~\eqref{eq:app:cgtur:finite-time-variance} and \eqref{eq:app:cgtur:scaled-variance})
\begin{equation}
    \Var(M_T)=T D_J^{\text{eq}}
,\end{equation}
which now has to be connected to the finite-time current variance $\Var(Q_T)$. The martingale property (cf. Eq. \eqref{eq:app:cgtur:martingale-property}) and $M_0=0$ imply
$\braket{M_T\mid\gamma(0)}_0=0$, and therefore
\begin{equation*}
    \braket{M_Tu_{\gamma(0)}}_0=0.
\end{equation*}
Moreover, $M_T$ is odd under time reversal, because both $Q_T$ and $u_{\gamma(T)}-u_{\gamma(0)}$ change sign under $\gamma(t) \mapsto\widetilde{\gamma}(t) = \gamma(T - t)$. Thus, we also have
\begin{equation*}
    \braket{M_Tu_{\gamma(T)}} = -\braket{M_Tu_{\gamma(0)}} = 0,
\end{equation*}
from which $\operatorname{Cov}(M_T, u_{\gamma(T)}-u_{\gamma(0)})=0$ follows.
Since $Q_T=M_T-\Delta u_T$, its variance is the sum of only two terms, $\Var(Q_T) = T D_J^{\text{eq}}+\Var(u_{\gamma(T)}-u_{\gamma(0)})$, which can be equivalently expressed as
\begin{equation}
    T\Var(J) = D_J^{\text{eq}}+\frac{\Var_0(\Delta u_T)}{T} \geq D_J^{\text{eq}}
    \label{eq:near-eq:variance-ordering}
.\end{equation}
Thus, at equilibrium, the scaled finite-time variance $T\operatorname{Var}_0(J)$is at least its long-time limit $D_J^{\mathrm{eq}}$. To complete the derivation, we combine this result with the long-time result Eq.~\eqref{eq:app_a:asymptotic-bound}.
Formally, we argue that for fixed $T>0$ the variance can be expanded as $T\Var_\theta(J)=T\Var(J)+O_T(\theta)$. Together with $\braket{J}_\theta=O(\theta)$, we have
\begin{align*}
    \sigmatur(J;T,\theta) & = \frac{2\braket{J}_\theta^2}{T\Var_\theta(J)} = \frac{2\braket{J}_\theta^2}{T\Var(J)} +O_T (|\theta|^3) \nonumber \\
    & \leq \frac{2\braket{J}_\theta^2}{D_J^{\text{eq}}} + O_T(|\theta|^3) \leq \sigmabl(\theta)+O_T(|\theta|^3)
\end{align*}
where the first inequality follows from Eq. \eqref{eq:near-eq:variance-ordering} and the second inequality is Eq.~\eqref{eq:app_a:asymptotic-bound}. In conclusion, the comparison 
\begin{align*}
    \sigmatur(J) = \frac{2 \braket{J}^2_\theta}{T \operatorname{Var} J} \leq \sigmabl + O(\theta^3)
    \label{eq:near-eq:finite-time-result}
\end{align*}
holds true up to quadratic order in $\theta$ in finite time in the stationary state, establishing that the observed-transition estimator for entropy production is at least as good as a TUR estimator constructed from any current observable $J$.

\subsection{Direct route to finite $T$ via the CGTUR}
\label{app:near-eq:cgtur-kl}

In this section, we strengthen the previous result to
\begin{equation}
    \sigmacgps \leq \sigmabl + O(|\theta|^3)
    \label{eq:near-eq:cg-kl}
\end{equation}
under the same assumption of equilibrium at $\theta = 0$. The derivation relates the minimizing electrical flow to a visible current and combines Thomson’s principle from Appendix~\ref{app:thomson} with the martingale construction from Appendix~\ref{app:technical:equality}. We also replace the reasoning via the Fisher information with the approach developed in Ref. \cite{dech18a}. We write $j_{ij}^{\theta}=\theta j_{ij}^{(1)}+O(\theta^2)$ and define
\begin{equation}
    \bar{\sigma} := 2\min_I\sum_{i<j} R_{ij}^{\mathrm{eq}}I_{ij}^2,
    \label{eq:near-eq:cg-quadratic}
\end{equation}
where $I_{ij}=-I_{ji}$, $\sum_j I_{ij}=0$, and $I_{ij}=j_{ij}^{(1)}$ on visible edges and where $R_{ij}^{\mathrm{eq}} = 1/t_{ij}$ denotes the inverse traffic of edge $ij$ evaluated at equilibrium $\theta = 0$.
To lowest nontrivial order in $\theta$, we have $\sigmacgps(\theta) = \theta^2 \bar{\sigma} +O(|\theta|^3)$.

Let $I^*_{ij}$ be the minimizer of Eq.~\eqref{eq:near-eq:cg-quadratic}. By Thomson's principle (see Eq. \eqref{eq:app_thomson:deriv} in Appendix~\ref{app:thomson}), there is a state function
$u_i$ such that 
\begin{align}
    \bar q_{ij}^{*} := 2R_{ij}^{\mathrm{eq}}I_{ij}^{*} = u_j - u_i
    \label{eq:near-eq:optimal-current}
\end{align}
on all hidden edges $ij$, i.e., all edges where $I^*_{ij}$ does not coincide with $j_{ij}^{(1)}$ already by construction. 
Consequently, $q_{ij}^{*}:=\bar q_{ij}^{*}-(u_j-u_i)$ vanishes on all hidden edges $ij$, so that the accumulated current $Q_T^*$ defined by these increments is a well-defined visible current. We now calculate mean and variance for $Q_T^*$.
Eq. \eqref{eq:near-eq:optimal-current} together with detailed balance and current conservation for $I^*_{ij}$ imply
\begin{equation}
    \sum_j k_{ij}^{0}\bar q_{ij}^{*} = \sum_j k_{ij}^{0} \frac{I_{ij}^{*}}{2 p_i^{\mathrm{eq}} k_{ij}^{0}}
       = \frac{1}{p_i^{\mathrm{eq}}}  \sum_j I_{ij}^{*} = 0
,\end{equation}
i.e., that the conditional mean increment vanishes in every state $i$ (cf. Eq. \eqref{eq:app:cgtur:q-bar-independent-increment}).
This is the characterizing property establishing that $M_T^*=Q_T^*+u_{\gamma(T)}-u_{\gamma(0)}$ is a martingale as in Appendix~\ref{app:technical:equality} for the equilibrium dynamics.
Its quadratic variation gives
\begin{equation}
    D_*^{\mathrm{eq}} = \sum_{ij}p_i^{\mathrm{eq}}k_{ij}^{0} (\bar q_{ij}^{*})^2 = 2 \bar{\sigma}
    \label{eq:near-eq:optimal-current-variance}
\end{equation}
for its equilibrium diffusion coefficient. Additionally, we have
\begin{align}
    \sum_{i<j}(j_{ij}^{(1)}-I_{ij}^{*})\bar q_{ij}^{*} = \sum_{\substack{i<j\\ \text{hidden}}}(j_{ij}^{(1)}-I_{ij}^{*}) (u_j - u_i) = 0
    \label{eq:near-eq:optimal-current-expectation}
,\end{align}
because an edge is either visible, implying $I^*_{ij} = j_{ij}^{(1)}$, or hidden, in which case Eq. \eqref{eq:near-eq:optimal-current} holds. The sum then vanishes because the sum over a current $j_{ij}^{(1)}-I_{ij}^{*}$ multiplied with the difference of a state function vanishes. Eq. \eqref{eq:near-eq:optimal-current-expectation} also implies
\begin{equation}
    J_*(\theta) :=\frac{\braket{Q_T^*}_\theta}{T} = \theta \bar{\sigma} + O(\theta^2)
    \label{eq:near-eq:optimal-current-mean}
\end{equation}
for the mean current. 
We now connect the statistics of the observed current to $\sigmabl$ through its characterization as a Kullback-Leibler divergence, which satisfies the variational inequality (cf. Ref. \cite{dech18a})
\begin{align*}
    D_{\mathrm{KL}}(P\Vert R) \geq \braket{F}_P-\ln\braket{e^F}_R
\end{align*}
for probability weights $P, R$ and observables $F$. We set $P =  P^\theta[\Gamma]$, $R = P^\theta[\widetilde{\Gamma}]$ such that, as before, the left-hand side becomes $\hat{\Sigma}^\theta$ (cf. Eq. \eqref{eq:app_a:finite-cgep}). We also set $F=a Q_T^*$ for real $a$ and define
\begin{align*}
    \lambda_\theta(a) := \lim_{T\to\infty}\frac{1}{T}\ln\braket{e^{aQ_T^*}}_{\theta}
.\end{align*}
Dividing by $T$ and taking the long-time limit yields
\begin{equation}
    \sigmabl \geq aJ_*(\theta)-\lambda_\theta(-a)
    \label{eq:near-eq:kl-variational}
\end{equation}
after using time-antisymmetry of $Q_T^*$, $Q_T^*[\Gamma] = - Q_T^*[\widetilde{\Gamma}]$ to conclude that $\braket{e^{aQ_T^*}}_{R, \theta} = \braket{e^{-aQ_T^*}}_{\theta}$. We expand $\lambda_\theta(- a)$ in $a$ around $a = 0$, and then set $a=\theta$ to obtain 
\begin{align}
    \lambda_\theta(-\theta) = - \theta J_*(\theta) + \frac{\theta^2}{2}D_*^{\mathrm{eq}} + O(|\theta|^3) =O(|\theta|^3)
\end{align}
where $J_*(\theta)$ and $D_*^{\mathrm{eq}}$ were identified using Eqs.~\eqref{eq:near-eq:optimal-current-mean} and \eqref{eq:near-eq:optimal-current-variance}, respectively. 
Finally, Equation~\eqref{eq:near-eq:kl-variational} implies $\sigmabl \geq \theta^2 \bar{\sigma} +O(|\theta|^3)$, establishing Eq.~\eqref{eq:near-eq:cg-kl}. 
It is important to note that although a long-time limit has been used to obtain Eq.~\eqref{eq:near-eq:kl-variational}, the result holds for any $T > 0$ because the CGTUR holds in finite time and gives the finite-time result
\begin{equation}
    \sigmatur(J;T,\theta) \leq \sigmacgps(\theta) \leq \sigmabl(\theta)+O(|\theta|^3)
    \label{eq:near-eq:direct-cgtur-final}
\end{equation}
for every visible current $J$ and every observation time $T>0$.

\section{Details on analytical and numerical calculations}
\label{app:numerical}

\subsection{Calculations for the analytical counterexample}
\label{app:numerical:analytical}

This section details the explicit calculations for the network depicted in Fig. \ref{fig:counterexample}.

\subsubsection{Steady-state occupation probabilities and visible current}

We start with the derivation of the steady-state probability distribution and current as given in Eq. \eqref{eq:tur-vs-bl:p-and-j}. In the network topology of Fig. \ref{fig:counterexample}, the states along the upper track from $A$ to $B$ are denoted by
{$U_0=A,U_1,\ldots,U_{L-1},U_L=B$}, those from $B$ to $A$ along the lower track by {$D_0=B,D_1,\ldots,D_{L-1},D_L=A$}.
Along each track, forward transitions (towards increasing $n$) have rate $r$, whereas reverse transitions have rate $\varepsilon r$. The observed transitions have rates $\kappa p$ for $B\to A$ and $\kappa q$ for $A\to B$, with $p+q=1$. 

We consider the case $0 < \varepsilon < 1$, but the final expressions remain valid for $\varepsilon = 0$. In the stationary state, the visible current $J$ relates to the stationary currents along the upper and lower tracks $j_U$ and $j_D$ via $J=j_U-j_D$. Stationarity at the internal vertices $U_n$, $D_n$ for $1 \leq n \leq L-1$ implies that
\begin{equation}
    j_U=r p^s_{U_n}
          -\varepsilon r p^s_{U_{n+1}},
    \qquad
    j_D=r p^s_{D_n}
          -\varepsilon r p^s_{D_{n+1}}
    \label{eq:numerical:analytical:track-currents}
\end{equation}
are independent of $n=0,\ldots,L-1$. Iterating these relations between the endpoints yields expressions containing a finite geometric sum
\begin{align}
    j_U = \frac{r(1-\varepsilon)}{1-\varepsilon^L} \left(p_A^s-\varepsilon^L p_B^s\right), \qquad j_D = \frac{r(1-\varepsilon)}{1-\varepsilon^L}  \left(p_B^s-\varepsilon^L p_A^s\right).
    \label{eq:numerical:analytical:track-currents-endpoints}
\end{align}
that expresses $j_U$ and $j_D$ as functions of $p_B^s$ and $p_A^s$, whereas the observed current is simply 
\begin{equation}
    J=\kappa(p p_B^s-q p_A^s).
\end{equation}

A similar calculation gives the individual occupations
\begin{align}
    p^s_{U_n} &= \frac{(1-\varepsilon^{L-n})p_A^s + (\varepsilon^{L-n}-\varepsilon^L)p_B^s}{1-\varepsilon^L}, \\
    p^s_{D_n} &= \frac{(1-\varepsilon^{L-n})p_B^s + (\varepsilon^{L-n}-\varepsilon^L)p_A^s}{1-\varepsilon^L},
    \qquad n=0,\ldots,L
\end{align}
for $0 \leq n \leq L$. We also obtain $p^s_{U_n}+p^s_{D_n}=p_A^s+p_B^s$ due to the particular symmetry of the system, i.e., the stationary distribution is uniform if opposite states are coarse-grained together. In particular, normalization reduces to $1 = L(p_A^s+p_B^s)$. For $n = 1$, this can also be verified directly by adding the two equations in Eq. \eqref{eq:numerical:analytical:track-currents} and using Eq. \eqref{eq:numerical:analytical:track-currents-endpoints} for $j_U$ and $j_D$ to obtain
\begin{equation}
    p^s_{U_1} + p^s_{D_1} = \frac{1}{\varepsilon} \left( p_A^s + p_B^s \right) - \frac{1}{\varepsilon} \left( p_A^s + p_B^s \right) \left( 1 - \varepsilon \right) = p_A^s + p_B^s
.\end{equation}
 We now introduce the shorthand
\begin{equation}
    \gamma_L
       :=r(1-\varepsilon)
         \frac{1+\varepsilon^L}{1-\varepsilon^L},
\end{equation}
and use $J=j_U-j_D$ together with Eq. \eqref{eq:numerical:analytical:track-currents-endpoints} for $j_U$, $j_D$ to obtain 
\begin{equation}
    J = \kappa(p p_B^s-q p_A^s)
       =\gamma_L(p_A^s-p_B^s).
\end{equation}
Combining this relation with the normalization $1 = L(p_A^s+p_B^s)$ yields
\begin{equation}
    p_A^s=\frac{\kappa p+\gamma_L}{L(\kappa+2\gamma_L)}, \qquad
    p_B^s=\frac{\kappa q+\gamma_L}{L(\kappa+2\gamma_L)}, \qquad
    J=\frac{\kappa\gamma_L(p-q)}{L(\kappa+2\gamma_L)}
    \label{eq:numerical:analytical:stationary-solution}
,\end{equation}
which is given as Eq. \eqref{eq:tur-vs-bl:p-and-j} in the main text. To calculate the steady-state entropy production rate, we note that $p_A^s+p_B^s = 1/L$ and therefore $L(j_U+j_D)=r(1-\varepsilon)$. The entropy production rate in the steady state therefore takes the form
\begin{equation}
    \sigma =J\ln\frac pq +L(j_U+j_D)\ln \frac 1\varepsilon = J \ln \frac pq +r (1-\varepsilon) \ln \frac1\varepsilon,
\end{equation}
stated in the main text. For $\varepsilon=0$, we have $\gamma_L=r$, $p^s_{U_n}=p_A^s$ and $p^s_{D_n}=p_B^s$ for $n=0,\ldots,L-1$. In this limit, $J$ remains finite, but $\sigma$ diverges logarithmically.

\subsubsection{Current variance for $\eps = 0$}
The long-time limit of the observable current's variance can be evaluated explicitly for the two-cycle system depicted in Fig.~\ref{fig:counterexample}\,b) in the case $\varepsilon = 0$. The basic idea is to calculate the full waiting-time distributions of all distinguishable events that comprise a single cycle $A\to B\to A$. Due to the Markov property of state $A$, successive cycles are statistically independent, so that the return to state $A$ is a renewal event. Additionally, due to the Markov property of state $B$, the duration of the cycle $A\to B\to A$ is the sum of the two independent durations of the $A\to B$ and the $B \to A$ snippets.

We define 
\begin{equation} 
    \lambda_A := \kappa q+r, \qquad \lambda_B := \kappa p+r, \qquad m := p-q, \qquad p+q=1. 
    \label{eq:app:numerical:analytical:notation}
\end{equation} 
At state $A$, the system either performs the observed transition $A\to B$, with rate $\kappa q$, or enters the upper hidden channel, with rate $r$. Let the binary variable $H_A\in\{0,1\}$ indicate that the hidden channel is chosen for $A\to B$. Analogously, $H_B$ indicates that upon leaving $B$ the lower hidden channel is chosen for the return $B \to A$. We denote their mean values as 
\begin{equation} 
    h_A := \braket{H_A} = \braket{H_A^2} = \frac{r}{\lambda_A}, \qquad h_B := \braket{H_B} = \braket{H_B^2} =\frac{r}{\lambda_B}. 
    \label{eq:app:numerical:analytical:bernoulli}
\end{equation} 
The observed current counts the observed transition $(BA)$ positively and $(AB)$ negatively. Thus, a single complete cycle $A\to B\to A$ accumulates the current
\begin{align} 
    Q & = -(1-H_A)+(1-H_B) = H_A-H_B \label{eq:app:numerical:analytical:renewal-charge} \\
    \text{with mean} \braket{Q} &= \frac{r}{\lambda_A} - \frac{r}{\lambda_B} \nonumber = \frac{r\kappa m}{\lambda_A\lambda_B} \quad \text{and variance } \operatorname{Var}(Q) = \frac{r\kappa q}{\lambda_A^2} + \frac{r\kappa p}{\lambda_B^2}
,\end{align}
where we used that $H_A$ and $H_B$ are independent Bernoulli variables.
The durations $T_A$ of the $A\to B$ snippet and $T_B$ of the $B \to A$ snippet are distributed as
\begin{align} 
    T_A = E_A + H_A G_A \qquad \text{and} \qquad T_B = E_B + H_B G_B ,
    \label{eq:app:numerical:cycle-times}
\end{align} 
where $E_{A}$ and $E_{B}$ are exponentially distributed with rate $\lambda_A$ and $\lambda_B$, respectively, while $G_A$ and $G_B$ are each the sum of the remaining $L-1$ exponentially distributed waiting times along the hidden channel. We write this distribution with PDF 
\begin{equation}
    p^{\mathrm{Erlang}}_{L-1, r}(t) = \frac{r^{L-1}}{(L-2)!} t^{L-2} e^{-rt}
\end{equation}
as $G_A, G_{B} \sim \mathrm{Erlang}(L-1,r)$. The waiting time $E_A$ of the exponential race is independent of which of its two possible transitions occurs. We can easily check that an Erlang random variable $G \sim \mathrm{Erlang}(L-1,r)$ satisfies
\begin{equation} 
    \braket{G} = \frac{L-1}{r}, \qquad \braket{G^2} = \frac{L(L-1)}{r^2}
    \label{eq:app:numerical:analytical:erlang}
.\end{equation} 
It follows that 
\begin{equation} 
    \braket{T_A} = \frac{L}{\lambda_A}, \quad \braket{T_B} = \frac{L}{\lambda_B} \quad \text{and} \quad  \braket{\tau} =  L\left( \frac{1}{\lambda_A} + \frac{1}{\lambda_B} \right) = \frac{L(\kappa +2r)}{\lambda_A\lambda_B}
    \label{eq:app:numerical:analytical:renewal-mean-time} 
\end{equation} 
for the averages of the snippet durations and the total cycle duration, $\tau=T_A+T_B$. Combining Eq. \eqref{eq:app:numerical:analytical:renewal-mean-time} and \eqref{eq:app:numerical:analytical:renewal-charge} gives the stationary current
\begin{equation} 
    J = \frac{\braket{Q}}{\braket{\tau}} = \frac{\kappa rm}{L(\kappa +2r)}
    \label{eq:app:numerical:analytical:renewal-current} 
.\end{equation} 
The asymptotic variance of $Q_T$, the total accumulated current over an entire observation from time $0$ to $T$, is given by
\begin{equation} 
    v := \lim_{T\to\infty} \frac{\operatorname{Var}(Q_T)}{T} = \frac{ \operatorname{Var}(Q-J\tau) }{ \braket{\tau}}
    \label{eq:app:numerical:analytical:renewal-reward-variance} 
,\end{equation}
because summing $Q_T$ is a renewal-reward process obtained by summing the current contributions of successive independent and identically distributed cycles. During a long time $T$ the process performs asymptotically $T/\langle\tau\rangle$ independent renewal cycles. The random variable $Q-J\tau$ has zero mean. Expanding its variance gives
\begin{equation} 
    \operatorname{Var}(Q-J\tau) = \operatorname{Var}(Q) + J^2\operatorname{Var}(\tau) - 2J\operatorname{Cov}(Q,\tau). 
    \label{eq:app:numerical:analytical:renewal-variance-decomposition} 
\end{equation} 
We now calculate the individual terms in Eq. \eqref{eq:app:numerical:analytical:renewal-variance-decomposition}, starting with the variance of the cycle time $\tau$. For the cycle times $T_A$, $T_B$ comprising the total duration $\tau$, we use Eq. \eqref{eq:app:numerical:cycle-times} and apply the identity $\Var{XY} = \braket{X^2} \braket{Y^2} - \braket{X}^2 \braket{Y}^2$ for the variance of the product of two independent random variables to $X = H_A, H_B$ and $Y = G_A, G_B$, respectively. After using
Eqs. \eqref{eq:app:numerical:analytical:bernoulli} and \eqref{eq:app:numerical:analytical:erlang}, we obtain 
\begin{align} 
    \operatorname{Var}(T_A) &= \operatorname{Var}(E_A) + \operatorname{Var}(H_A G_A) = \frac{1}{\lambda_A^2} + h_A \braket{G_A^2} - h_A^2 \braket{G_A}^2 = \frac{ L\left[r+(L-1)\kappa q\right]}{r \lambda_A^2} \\
    \text{and } \operatorname{Var}(T_B) &= \operatorname{Var}(E_B) + \operatorname{Var}(H_B G_B) = \frac{1}{\lambda_B^2} + h_B \braket{G_B^2} - h_B^2 \braket{G_B}^2  = \frac{ L\left[r+(L-1)\kappa p\right]}{r \lambda_B^2}. 
\end{align} 
Since the durations $T_A$ and $T_B$ are independent, the variance of the total duration $\tau = T_A + T_B$ is
\begin{equation} 
    \operatorname{Var}(\tau) = \frac{ L\left[r+(L-1)\kappa q\right] }{ r\lambda_A^2 } + \frac{ L\left[r+(L-1)\kappa p\right] }{ r\lambda_B^2 }. 
    \label{eq:app:numerical:analytical:renewal-var-tau} 
\end{equation} 
To evaluate the last term in Eq. \eqref{eq:app:numerical:analytical:renewal-variance-decomposition}, we note that the correlation between the current $Q$ and the cycle duration $\tau$ originates from the fact that choosing a hidden channel adds $L-1$ additional exponential waiting times. Since the waiting time $E_A$ for the exponential race is independent of its outcome, 
\begin{align} 
    \operatorname{Cov}(H_A,T_A) = \operatorname{Cov}(H_A,H_A G_A) = \braket{H_A G_A} - \braket{H_A} \braket{H_A G_A} = h_A(1-h_A) \braket{G_A} = \frac{(L-1)\kappa q}{\lambda_A^2} 
,\end{align} 
where we have used $\braket{H_A G_A} = \braket{G_A \cdot P(H_A = 1)} = h_A \braket{G_A}$. A similar calculation yields $\operatorname{Cov}(H_B,T_B) = \frac{(L-1)\kappa p}{\lambda_B^2}$.
Since the snippets $A \to B$ and $B \to A$ have independent statistics due to the Markov property of state $B$, correlations between random variables defined on different parts vanish. 
Since $Q=H_A-H_B$ and $\tau=T_A+T_B$, we have
\begin{equation} 
    \operatorname{Cov}(Q,\tau) = \operatorname{Cov}(H_A,T_A) - \operatorname{Cov}(H_B,T_B)=  (L-1)\kappa \left( \frac{q}{\lambda_A^2} - \frac{p}{\lambda_B^2} \right).
    \label{eq:app:numerical:analytical:renewal-cov} 
\end{equation} 
With all terms assembled, we substitute Eqs.~\eqref{eq:app:numerical:analytical:renewal-charge}, \eqref{eq:app:numerical:analytical:renewal-var-tau}, and \eqref{eq:app:numerical:analytical:renewal-cov} into Eq. \eqref{eq:app:numerical:analytical:renewal-variance-decomposition} to evaluate Eq.~\eqref{eq:app:numerical:analytical:renewal-reward-variance} as 
\begin{align} 
    v = \frac{1}{\langle\tau\rangle} \Bigg[ & \frac{r\kappa q}{\lambda_A^2} + \frac{r\kappa p}{\lambda_B^2} 
    \, + \, J^2 \left( \frac{ L\left[r+(L-1)\kappa q\right] }{ r\lambda_A^2 } + \frac{ L\left[r+(L-1)\kappa p\right] }{ r\lambda_B^2 } \right) 
    \, - \,  2J(L-1)\kappa  \left( \frac{q}{\lambda_A^2} - \frac{p}{\lambda_B^2} \right) \Bigg]
    \label{eq:app:numerical:analytical:renewal-v-intermediate} 
.\end{align} 
In the limit of fast transitions along the observed edge, $\kappa \gg r$, we can use $J\simeq rm/L$ and $1/\!\braket{\tau} \simeq \kappa pq/L$ to simplify Eq.~\eqref{eq:app:numerical:analytical:renewal-v-intermediate} to obtain the estimator $\sigmatur$ as
\begin{align} 
    v & \simeq \frac{r}{L^2} \left[ L(1-m^2)+m^2 \right] \\
    \sigmatur = \frac{2J^2}{v} & \simeq \frac{ 2rm^2 }{ L(1-m^2)+m^2 }
.\end{align}
Although not needed in the main text, we report that Eq. \eqref{eq:app:numerical:analytical:renewal-v-intermediate} can be simplified slightly. In a tedious but purely algebraic calculation, we can use (cf. Eq. \eqref{eq:app:numerical:analytical:notation})
\begin{equation} 
    p=\frac{1+m}{2}, \qquad q=\frac{1-m}{2}, \qquad \lambda_A+\lambda_B=\kappa +2r, \qquad \lambda_B-\lambda_A=\kappa m,  
\end{equation}
and Eq.~\eqref{eq:app:numerical:analytical:renewal-current} to express Eq. \eqref{eq:app:numerical:analytical:renewal-v-intermediate} only in terms of $\kappa , r, m$ and $L$ as
\begin{equation}
    v = \frac{ \kappa r \left\{ \kappa^2\left[L(1-m^2)+m^2\right] + 2\kappa r(2L-m^2) + 4Lr^2 \right\} }{ L^2(\kappa +2r)^3 }
    \label{eq:app:numerical:analytical:two-channel-exact-variance} 
.\end{equation} 

\subsection{Numerical details for the four-state network in Fig. \ref{fig:fourstate} and the counterexample in Fig. \ref{fig:counterexample}}
\label{app:numerical:fourstate} \label{app:numerical:counterexample}

\paragraph{Transition rates for Fig. \ref{fig:fourstate}:} The network depicted in Fig. \ref{fig:fourstate} has visible edges $12$, $23$ and hidden edges $13$, $14$, and $34$. Rates are expressed in units of inverse time.
In both sweeps,
\begin{equation}
    k_{12}=k_{21}=k_{32}=k_{13}=k_{34}=k_{41}=1,
    \qquad
    k_{24}=k_{42}=0.
\end{equation}
For Fig.~\ref{fig:fourstate}\,c), we set $k_{14}=k_{43}=k_{31}=2$, leading to $\mathcal A_{\mathrm h} :=\ln[(k_{14}k_{43}k_{31})/(k_{41}k_{34}k_{13})] = 3\ln2$ for the affinity of the hidden cycle. Both the main figure and the inset vary $k_{23}$ over $[0.1,100]$, using 301 logarithmically spaced values on a logarithmic $x$-axis. For Fig.~\ref{fig:fourstate}\,d), we instead set $k_{23}=2$ and vary
\begin{equation}
    k_{14}=k_{43}=k_{31}
    =e^{\mathcal A_{\mathrm h}/3},
\end{equation}
using 181 equally spaced values of $\mathcal A_{\mathrm h}\in[0,22]$. The main figures use a logarithmic $y$-axis, whereas the insets use a linear scale ranging from $0$ to $1$ for the depicted quality factors. The increments of the current $J$ used for evaluating the TUR are $q_{12}=q_{23}=1/2$, $q_{21}=q_{32}=-1/2$, and zero on hidden edges, so that $\braket{J}=j_{12}=j_{23}$. The integrated currents through $12$ and $23$ differ by at most a finite boundary term. Thus this choice of increments has the same mean current and asymptotic variance as either visible edge alone.

\paragraph{Notation for Fig. \ref{fig:counterexample}:} The $2L$ states are ordered as $A,U_1,\ldots,U_{L-1},B,D_1,\ldots,D_{L-1}$. The observed rates are $k_{BA}=\kappa_Lp_L$ and $k_{AB}=\kappa_Lq_L$.
The scaling as a function of $L$ is given by Eq. \eqref{eq:counterexample:numerical-scaling}. Rates are measured in units of the fixed forward
rate $r$, i.e., in the figures we set $r=1$. Appendix \ref{app:numerical:analytical} already gives the stationary probabilities and the mean visible current for finite $\eps_L$ and finite reverse rates $\varepsilon_Lr$. 
The visible current has increments $q_{BA}=1$, $q_{AB}=-1$, and $q_{ij}=0$ on hidden edges.

\paragraph{Current fluctuations and TUR estimator:} 
The scaled variance $D_J$ is evaluated using the function $u_i$ that solves the Poisson problem \eqref{eq:app:cgtur:u-poisson-eq} with the normalization $\sum_i p_i^su_i=0$ and the formula derived in Eq.~\eqref{eq:app:cgtur:scaled-variance},
\begin{equation}
    D_J=\sum_{ij}p_i^sk_{ij}
       \bigl(q_{ij}+u_j-u_i\bigr)^2, \qquad 
\end{equation}
from which we directly obtain $\sigmatur= 2J^2/D_J$. Note that this method requires only the solution of a linear system  \eqref{eq:app:cgtur:u-poisson-eq} for the unperturbed generator while avoiding differentiation of a tilted-generator eigenvalue as in, e.g., Refs.~\cite{bara15, li19}. The relation to tilted-generator perturbation is briefly discussed in Appendix~\ref{app:technical:poisson}.

\paragraph{Coarse-grained pseudo-entropy production rate:} 
This quantity can be calculated from the known rules for parallel and series resistances, where the resistance is given by the inverse traffic $1/R_{ij} = t_{ij}$. Applying these rules to the four-state network depicted in Fig. \ref{fig:fourstate}, we obtain $R_{\mathrm{eff}} = \left[ R_{13}^{-1}+(R_{14}+R_{34})^{-1} \right]^{-1}$. We conduct the calculation for Fig. \ref{fig:counterexample} more explicitly. Counting each edge once, the series resistances of the upper track $\mathcal E_U$ and the lower track $\mathcal E_D$ are
\begin{align*}
    R_U=\sum_{(ij)\in\mathcal E_U}\frac{1}{t_{ij}}, \qquad
    R_D=\sum_{(ij)\in\mathcal E_D}\frac{1}{t_{ij}}
,\end{align*}
whereas the visible traffic is $t_{\mathrm{vis}}=\kappa_L(p_Lp_B^s+q_Lp_A^s)$. To evaluate the resistance, we imagine that the fixed current $J$ on the visible track is split along the two hidden tracks, which places $R_U$ and $R_D$ parallel behind $1/t_{\mathrm{vis}}$ in a series. The resulting coarse-grained pseudo-entropy production is
\begin{equation*}
    \sigmacgps
       =2J^2\left[
          \frac{1}{t_{\mathrm{vis}}}
          +\left(R_U^{-1}+R_D^{-1}\right)^{-1}
       \right]
.\end{equation*}
Figure \ref{fig:counterexample} c) depicts $\sigmatur$, $\sigmacgps$, $\sigma$ and $\sigmabl$ for integer values of $L$ sampled approximately uniformly on a logarithmic grid from $3$ to $300$.

\paragraph{Waiting-time distributions and observed-transition estimator:}
The waiting-time distributions are calculated from the absorbing generator construction of Refs. \cite{vdm22,haru22}. 
We define the absorbing backward (``row-vector convention'') generator $S$ that retains all hidden off-diagonal rates $S_{ij} = k_{ij}$, sets all observed off-diagonal entries to zero, and keeps the original diagonal entries $S_{ii}=-\sum_{j\ne i}k_{ij}$.
For observed transitions $I=(ij)$ and $J=(kl)$,
\begin{equation}
    \psi_{(ij)\to(kl)}(t)
    =k_{kl}[e^{tS}]_{jk}.
    \label{eq:numerical:killed-wtd}
\end{equation}
These joint waiting-time densities, together with the stationary event rates $\pi_{(ij)}=p_i^s k_{ij}$, determine the observed-transition estimator $\sigmabl$ as specified in Eq. \eqref{eq:intro:bl-estimator}.

In the specific topology and configuration of visible transitions in Fig. \ref{fig:fourstate}, removing the observed transitions isolates state $2$. Let $H$ denote the $3 \times3$ submatrix obtained by restricting $S$ to the hidden states $(1,3,4)$. In this case, we can define clockwise weights $w_{13}(t) = p_2^s k_{21}k_{32}[e^{tH}]_{13}$ and their counterclockwise reverse $w_{31}(t) =p_2^s k_{23}k_{12}[e^{tH}]_{31}$, which satisfy $\int_0^\infty[w_{31}(t)-w_{13}(t)]\,dt=\braket{J}$ and simplify the observed-transition estimator to
\begin{equation}
    \sigmabl
    =\int_0^\infty
      \left[w_{13}(t)-w_{31}(t)\right]
      \ln\frac{w_{13}(t)}{w_{31}(t)}
      \,dt
    \label{eq:fourstate:ot-reduction}
.\end{equation}

In Fig. \ref{fig:counterexample}, the waiting-time distributions are not needed for the explicit evaluation of $\sigmabl$ due to symmetry. The same-sign waiting-time densities are given by
\begin{equation}
    \psi_{+\to+}(t)=\kappa_Lp_L[e^{tS}]_{AB},
    \qquad
    \psi_{-\to-}(t)=\kappa_Lq_L[e^{tS}]_{BA}.
    \label{eq:counterexample:killed-wtd}
\end{equation}
where we note that the network symmetry gives $\psi_{+\to+}(t)/\psi_{-\to-}(t)=p_L/q_L$, i.e., the normalized conditional waiting time distributions coincide.
The waiting-time densities are evaluated from the matrix exponential in Eq.~\eqref{eq:counterexample:killed-wtd}. The normalization and rescaling by the conditional mean waiting time, which are necessary to calculate $\Phi(\tau)$ as depicted in Fig. \ref{fig:counterexample} d),  
can be obtained directly from the absorbing generator. After setting $b_+=\kappa_Lp_Le_B$ to specify that the next observed transition should be $+ = (BA)$, we can calculate
\begin{align*}
    P_{+\to+} & =\int_0^\infty\psi_{+\to+}(t)\,dt =\left[(-S)^{-1}b_+\right]_A, \\
    \braket{t} & = \frac{\int_0^\infty t\psi_{+\to+}(t)\,dt}
         {P_{+ \to +}} = \frac{\left[(-S)^{-2}b_+\right]_A}{P_{+\to+}}.
\end{align*}
for 
the probability $P_{+\to+}$ that the next observed transition has sign $+$, given that the preceding observed transition had sign $+$, and the corresponding conditional mean waiting time $\braket{t}$. These expressions follow by integrating the matrix exponential and are evaluated by an ordinary solver for linear systems. The distribution $\Phi(\tau)$ depicted in Fig. \ref{fig:counterexample} d) is then obtained from Eq.~\eqref{eq:counterexample:conditional-wtd}. This figure depicts the distributions for $L=2, 3,10,30,100$ using $1801$ equally spaced points in $0\leq \tau \leq 2.5$ (with normalization over $0 \leq \tau < \infty$). 

\providecommand{\newblock}{}

\end{appendices}

\end{document}